\UseRawInputEncoding

\documentclass[
  aps,prl,reprint,amsmath,amssymb,floatfix,
  citeautoscript,noeprint,superscriptaddress
]{revtex4-2}

\usepackage{dsfont}
\usepackage{lipsum}
\usepackage{bibentry}
\usepackage[english]{babel}
\usepackage[dvipsnames]{xcolor}
\usepackage{graphicx}
\usepackage[caption=false]{subfig}
\usepackage{amsmath,amssymb,bm}
\usepackage[version=3]{mhchem}
\usepackage{verbatim}
\usepackage{multirow}
\usepackage{dcolumn}
\usepackage{float}
\usepackage{nicefrac}
\usepackage{siunitx}
\DeclareSIUnit{\kcal}{kcal}
\DeclareSIUnit{\kcalmol}{\kcal\per\mole}
\DeclareSIUnit{\kjmol}{\kilo\joule\per\mole}
\NewDocumentCommand{\printkcalmol}{o}{%
  \IfNoValueTF{#1}{\si{\kcalmol}}{\SI{#1}{\kcalmol}}%
}
\usepackage{booktabs}
\usepackage{chemformula}
\usepackage{wrapfig}
\usepackage{enumitem}
\usepackage{transparent}
\usepackage[colorlinks,allcolors=black,citecolor=blue,urlcolor=blue]{hyperref}
\usepackage{tcolorbox}
\usepackage{relsize}
\hypersetup{
    citecolor=purple,
    colorlinks=true,
    linkcolor=black,
    urlcolor=purple,
    }
\usepackage{etoolbox}

\usepackage[OT1]{fontenc}

\usepackage{sansmathfonts}
\ifdefined\XeTeXversion
\AtBeginDocument{%
  \DeclareFontShape{OT1}{xcmss}{bx}{n}{<->cmssbx10}{}%
}
\fi
\usepackage[justification=centerlast, font={sf}, labelfont={bf}]{caption}
\newcommand{\SIref}[1]{\ref{si-#1}}

\makeatletter
\def\@fnsymbol#1{%
  \ifcase#1\or a\or *\or *\or *\or *\else\@ctrerr\fi}
\makeatother

\begin{document}

\author{Benjamin X. Shi}
\email{mail@benjaminshi.com}
\affiliation{Initiative for Computational Catalysis, Flatiron Institute, 160 5th Avenue, New York, NY 10010, USA}
\author{Kousuke Nakano}
\affiliation{Center for Basic Research on Materials (CBRM), National Institute for Materials Science (NIMS), 1-2-1 Sengen, Tsukuba, Ibaraki 305-0047, Japan}
\author{Dario Alf{\`e}}
\affiliation{Dipartimento di Fisica Ettore Pancini, Universit\`a di Napoli Federico II, Monte S. Angelo, I-80126 Napoli, Italy}
\affiliation{Department of Earth Sciences, University College London, Gower Street, London WC1E 6BT, United Kingdom}
\affiliation{Thomas Young Centre and London Centre for Nanotechnology, 17-19 Gordon Street, London WC1H 0AH, United Kingdom}
\author{Andrea Zen}
\email{andrea.zen@unina.it}
\affiliation{Dipartimento di Fisica Ettore Pancini, Universit\`a di Napoli Federico II, Monte S. Angelo, I-80126 Napoli, Italy}
\affiliation{Department of Earth Sciences, University College London, Gower Street, London WC1E 6BT, United Kingdom}

\title{Pseudopotential localization errors in diffusion quantum Monte Carlo atomization energies}
\date{\today}

\begin{abstract}
Diffusion quantum Monte Carlo (DMC) is a well-established method for studying the electronic structure and energetics of molecules and materials.
The majority of DMC calculations rely on nonlocal pseudopotentials, which introduce a sign problem.
The required localization approximations to address this problem introduce uncontrolled errors (on top of the pseudopotential error) that can depend on the chosen scheme.
Here, we estimate localization errors in the atomization energies of 12 diatomic molecules using all-electron (AE) DMC references corrected for intrinsic pseudopotential effects.
We compare four localization schemes: the locality approximation (LA), T-move (TM), and their determinant variants (DLA and DTM).
We find that both TM and DTM yield stable calculations and close agreement with these corrected AE references.
However, TM can depend significantly on the choice of Jastrow factor, whereas DTM is independent of it by construction.
Finally, we show that these localization errors can often be smaller than the pseudopotential errors and errors in the nodal surface.
These findings provide new insights and guidance for selecting localization approximations to support future DMC calculations.

\end{abstract}

\maketitle

\section{Introduction}

Diffusion quantum Monte Carlo (DMC) has become a premier many-body approach for obtaining correlated electronic energies across chemistry, materials science, and condensed-matter physics.
It is often used where density functional theory (DFT) falls short~\cite{santraAccuracyDensityfunctionalTheory2008,hongoFailureConventionalDensity2010,trailQuantumMonteCarlo2017a,iyerFiniteSizeErrorCancellation2022a}, with applications spanning molecular systems~\cite{dashExcitedStatesSelected2019,cuzzocreaReferenceExcitationEnergies2022,maugerPerformanceDiffusionMonte2025,benaliApplicationDiffusionMonte2014,dubeckyNoncovalentInteractionsQuantum2016,dellapiaHowAccurateAre2024}, surfaces~\cite{shinDiffusionMonteCarlo2019a,powellQuantumMonteCarlo2020a}, and exotic materials~\cite{drummondQuantumMonteCarlo2015,niuStableSolidMolecular2023,mitraManybodyInitioDiffusion2015,zhengComputationCorrelatedMetalInsulator2015,annaberdiyevRoleElectronCorrelations2023}.
In recent years, advances in high-performance computing, including GPU-accelerated implementations~\cite{kimQMCPACKOpenSource2018,kentQMCPACKAdvancesDevelopment2020,nakanoJQMCJAXbasedInitio2026}, together with automated workflow tools such as Nexus~\cite{krogelNexusModularWorkflow2016} and TurboGenius~\cite{nakanoTurboGeniusPythonSuite2023}, are enabling DMC to move beyond bespoke studies of a few systems towards large datasets for machine-learning models~\cite{benaliPushingAccuracyLimit2025,huangDMCAccuracyChemical2023,khanQuantumMechanicalDataset2025}.
These developments motivate the need for reproducible, consistent DMC workflows and a deeper understanding of the approximations that affect their accuracy.

Pseudopotentials are a key approximation in practical DMC calculations~\cite{foulkesQuantumMonteCarlo2001}.
By replacing explicit core electrons, they mitigate the steep $Z^{5.0}$--$Z^{6.5}$ cost scaling of all-electron DMC with atomic number $Z$~\cite{ceperleyStatisticalErrorGreens1986,hammondValenceQuantumMonte1987,maAllelectronQuantumMonte2005,nakanoSpeedingInitioDiffusion2020}.
Pseudopotentials typically contain nonlocal operators that introduce an additional sign problem, requiring localization approximations that add uncontrolled localization errors beyond the intrinsic pseudopotential error~\cite{hammondValenceQuantumMonte1987, mitasNonlocalPseudopotentialsDiffusion1991a, casulaLocalityApproximationStandard2006,zenNewSchemeFixed2019, krogelMagnitudePseudopotentialLocalization2017}.
Four main localization schemes are available, but their relative strengths and weaknesses across different systems and properties remain incompletely understood.
The locality approximation (LA) aims to overcome this issue by localizing the entire nonlocal
pseudopotential using the trial wavefunction~\cite{mitasNonlocalPseudopotentialsDiffusion1991a},
whereas the T-move scheme (TM) localizes only the sign-violating
contributions and samples the remaining nonlocal
transitions~\cite{casulaLocalityApproximationStandard2006,casulaSizeconsistentVariationalApproaches2010a,andersonNonlocalPseudopotentialsTimestep2021}.
The determinant locality approximation (DLA) and determinant T-moves
(DTM) instead use the determinantal component of the trial wavefunction
in the corresponding localization steps~\cite{zenNewSchemeFixed2019, dellapiaReproducibilityFixednodeDiffusion2025, hammondValenceQuantumMonte1987}.

It is difficult a priori to determine the level of localization error and which scheme is best for a chosen property or system.
For example, LA and TM can yield closely agreeing relative (i.e., interaction, atomization, cohesive etc.) energies~\cite{gurtubayDissociationEnergyWater2007,pozzoStructuralPropertiesEnthalpy2008,badinskiTotalForcesDiffusion2008,doblhoff-dierQuantumMonteCarlo2017b,vlaisavljevichPerformanceVanWaals2017b}, while for such properties, a different system may yield more significant differences~\cite{santanaStructuralStabilityDefect2015,doblhoff-dierDiffusionMonteCarlo2016,vlaisavljevichPerformanceVanWaals2017b,zenNewSchemeFixed2019}.
%
%
Both schemes also hold a dependence on Jastrow factor, 
which can be shown to alter results and therefore performance~\cite{yuSystematicAssessmentErrors2015,nazarovBenchmarkingPseudopotentialFixednode2016,doblhoff-dierDiffusionMonteCarlo2016,krogelMagnitudePseudopotentialLocalization2017,dzubakQuantitativeEstimationLocalization2017,fantaNoncovalentInteractionsQuantum2021,huangAccuracyDiffusionQuantum2025},
as well as reproducibility across different implementations and functional forms of the Jastrow factor~\cite{dellapiaReproducibilityFixednodeDiffusion2025}.
DLA and DTM eliminate this Jastrow dependence from the energy in the zero-time-step limit~\cite{zenNewSchemeFixed2019}, while maintaining a dependence on the determinant.
However, while DLA has been well validated for noncovalent interactions~\cite{al-hamdaniInteractionsLargeMolecules2021,huangAccuracyDiffusionQuantum2025, shiSystematicDiscrepanciesReference2025}, its application to broader sets of properties remains limited~\cite{zhouDiffusionMonteCarlo2024,zenNewSchemeFixed2019}.
Even more so is DTM, with very few studies and implementations to date~\cite{dellapiaReproducibilityFixednodeDiffusion2025, nakanoBasisSetIncompleteness2025}.

These developments motivate systematic comparisons of the accuracy of all four localization schemes, particularly the less extensively studied determinant variants.
An eleven-code comparison by \citet{dellapiaReproducibilityFixednodeDiffusion2025} examined all four schemes for the water--methane dimer and demonstrated the reproducibility of TM, DLA, and DTM.
However, the dimer's weak interaction energy and closely grouped predictions provide limited discrimination among these schemes, motivating tests on more demanding properties.
Finally, while previous studies have often compared localization schemes, agreement between them does not rule out a shared localization bias~\cite{krogelMagnitudePseudopotentialLocalization2017}, motivating the need for explicit quantification of the error in each scheme.

In this work, we aim to estimate and compare the localization errors introduced by the LA, TM, DLA and DTM localization schemes, with particular focus on the latter two.
To inform reproducible DMC workflows, we use representative Jastrow forms with automated optimization, avoiding extensive tuning for individual systems.
We study the atomization energies of 12 diatomic molecules selected from the W4-17 dataset~\cite{kartonW417DiverseHighconfidence2017}, which are typically the most difficult properties to get correct in thermochemistry datasets~\cite{goerigkLookDensityFunctional2017c,liangGoldstandardChemicalDatabase2025}.
We use all-electron DMC references corrected for intrinsic pseudopotential effects estimated at the CCSD(T) level, subject to the fixed-node and numerical-bias assumptions specified below.
We find DLA deviations from these corrected references exceeding \SI{1}{\kcalmol} for some atomization energies.
But while both LA and TM are shown to give good properties, we highlight the instability of the former and sensitivity of the latter to the Jastrow.

\section{Theoretical background}
\label{sec:theoretical-background}

\subsection{Overview of diffusion quantum Monte Carlo}

DMC projects a trial wavefunction $\Psi_T$ toward the ground
state $\Phi_0$ through imaginary-time evolution~\cite{foulkesQuantumMonteCarlo2001,annarelliBriefIntroductionDiffusion2024}.
The integration of the imaginary-time Schr\"{o}dinger equation from $\Psi_T$ at $t=0$ yields the wavefunction $\phi(\mathbf{R},t)$ at imaginary time $t$ and the electronic configuration $\mathbf{R}$,
which is proportional to the ground-state wavefunction $\Phi_0(\mathbf{R})$
in the long-time limit $t\to\infty$.

In the importance-sampling formulation of DMC, the function $f(\mathbf{R},t)=\Psi_T(\mathbf{R})\phi(\mathbf{R},t)$ is propagated forward in time according to 
\[  
f(\mathbf{R}',t+\tau)
=
\int
G(\mathbf{R}'\leftarrow\mathbf{R},\tau)
f(\mathbf{R},t) \,d\mathbf{R}
\,,
\]
where $G$ is the importance-sampling Green's function
\begin{equation}
G(\mathbf{R}'\leftarrow\mathbf{R},t)
=
\frac{\Psi_T(\mathbf{R}')}{\Psi_T(\mathbf{R})}
\left\langle \mathbf{R}' \left|
e^{-t\hat H_0}
\right| \mathbf{R} \right\rangle,
\label{eq:theory-green-function}
\end{equation}
and $\hat H_0$ is the electronic Hamiltonian.
Thus, $f$ evolves according to
\(
f(\mathbf{R}',t) =
\int G(\mathbf{R}'\leftarrow\mathbf{R},t)
\Psi_T(\mathbf{R})^2 \,d\mathbf{R}
\).
The formal long-time limit, after normalization, is proportional to
$\Psi_T(\mathbf{R}')\Phi_0(\mathbf{R}')$.
%
The imaginary-time evolution in DMC is implemented as a branching-drift-diffusion process, with the Green's function approximated by a product of short-time propagations.
This implementation implies that the Green's function $G$ is interpreted as a transition probability and $f$ as a probability density.
Starting from $f(\mathbf{R},0)=\Psi_T(\mathbf{R})^2$, we represent this
probability density by an ensemble of $N_{\mathrm w}$ walkers, each
corresponding to an electronic configuration
$\mathbf{R}_w$.
The population of walkers is evolved in time according to $G$.

However, fermions have antisymmetric wavefunctions, which can take negative values, and therefore $f$ cannot be interpreted as a probability density.
This is known as the \emph{sign problem}, which is typically addressed by the fixed-node (FN) approximation.
The fixed-node approximation adds a potential
$\hat V_{\mathrm{FN}}$ to $\hat H_0$, giving
$\hat H_{\mathrm{FN}}=\hat H_0+\hat V_{\mathrm{FN}}$, which replaces
$\hat H_0$ in Eq.~\ref{eq:theory-green-function}.
This potential controls the sign problem by imposing an infinite barrier
on the trial nodal surface $\Psi_T(\mathbf{R})=0$, so the projection
converges to the lowest-energy state consistent with these nodes,
$\Phi_{\mathrm{FN}}$~\cite{foulkesQuantumMonteCarlo2001,annarelliBriefIntroductionDiffusion2024}.

Some DMC packages, such as TurboRVB, employ the lattice-regularized variant of DMC, denoted LRDMC~\cite{casulaDiffusionMonteCarlo2005a}. LRDMC is a continuous version of the Green's function Monte Carlo technique~{\cite{sorellaGreenFunctionMonte2000}} based on a lattice-discretized Hamiltonian. As in conventional DMC, the ground-state energy under the fixed-node approximation can be obtained starting from a given trial wave function by iterative projections. 
LRDMC energies agree with DMC ones using the same trial wave function~\cite{dellapiaReproducibilityFixednodeDiffusion2025}, provided that all controllable errors are removed.
For algorithmic details, see the relevant textbook~\cite{beccaQuantumMonteCarlo2017a} and papers~\cite{casulaDiffusionMonteCarlo2005a, nakanoSpeedingInitioDiffusion2020, nakanoLoadbalancedDiffusionMonte2025}.

\subsection{Nonlocal pseudopotentials and localization approximations}

Pseudopotentials replace explicit core electrons, reducing the
aforementioned steep $Z$ scaling relative to all-electron
DMC~\cite{hammondValenceQuantumMonte1987, maAllelectronQuantumMonte2005}.
Employment of the nonlocal pseudopotential yields non-local terms $\hat V_{\mathrm{NL}}$ in the Hamiltonian, such that 
\[
\hat H_{\mathrm{FN}} = \hat K + \hat V_\mathrm{L} + \hat V_{\mathrm{NL}} + \hat V_\mathrm{FN} \,, 
\]
where $\hat K$ is the kinetic energy operator, $\hat V_\mathrm{L}$ is the local potential and $\hat V_\mathrm{FN}$ is the fixed-node potential.

The nonlocal operator $\hat V_{\mathrm{NL}}$ introduces an additional \emph{sign problem}. 
Indeed, the Hamiltonian can be written as the sum of a local Hamiltonian
$\hat H_{\mathrm{FN}}^{\mathrm{loc}} = \hat K + \hat V_\mathrm{L} + \hat V_\mathrm{FN}$ 
and a nonlocal operator $\hat V_{\mathrm{NL}}$.
Using the Zassenhaus formula we can approximate the exponential 
\(
e^{-\tau \hat H_{\mathrm{FN}}} \approx e^{-\tau \hat V_{\mathrm{NL}}} e^{-\tau \hat H_{\mathrm{FN}}^{\mathrm{loc}}}
\)
for a small time-step $\tau$,
therefore the Green's function can then be approximated as
\[
G(\mathbf{R}'\leftarrow\mathbf{R},\tau)
\approx
\int
T_{\mathrm{NL}}(\mathbf{R}'\leftarrow\mathbf{R}'',\tau) 
G_{\mathrm{loc}}(\mathbf{R}''\leftarrow\mathbf{R},\tau) \,
\,d\mathbf{R}''
\,,
\]
where $G_{\mathrm{loc}}$ is the Green's function associated with the local Hamiltonian $\hat H_{\mathrm{FN}}^{\mathrm{loc}}$, and it can be interpreted as a transition amplitude, while $T_{\mathrm{NL}}$ is the Green's function associated with the nonlocal operator $\hat V_{\mathrm{NL}}$.
For small $\tau$ we can approximate
\(
e^{-\tau \hat V_{\mathrm{NL}}} \approx 1 - \tau \hat V_{\mathrm{NL}}
\), so 
\[
T_{\mathrm{NL}}(\mathbf{R}'\leftarrow\mathbf{R},\tau) \approx
\delta(\mathbf{R}'-\mathbf{R}) - \tau \frac{\Psi_T(\mathbf{R}')}{\Psi_T(\mathbf{R})} \langle \mathbf{R}'|\hat V_{\mathrm{NL}}|\mathbf{R}\rangle
\,, \]
where $\delta$ is the $3N$-dimensional Dirac delta function, with $N$ the number of electrons.
The off-diagonal elements of $T_{\mathrm{NL}}$ can be negative (when $\mathbf{R}\neq\mathbf{R}'$ and $\frac{\Psi_T(\mathbf{R}')}{\Psi_T(\mathbf{R})} \langle \mathbf{R}'|\hat V_{\mathrm{NL}}|\mathbf{R}\rangle > 0$), which prevents its interpretation as a transition probability.

The sign problem due to the pseudopotential non-local terms is addressed through localization approximations~\cite{hammondValenceQuantumMonte1987, mitasNonlocalPseudopotentialsDiffusion1991a, casulaLocalityApproximationStandard2006, zenNewSchemeFixed2019}.
These approximations replace all or part of the nonlocal operator by a
multiplicative potential constructed from a component of the trial
wavefunction.
For most standard DMC calculations, the trial wavefunction can be
represented as 
\[
\Psi_T (\mathbf{R}) =\mathcal D (\mathbf{R}) \, e^{J(\mathbf{R})}
\,,
\]
with antisymmetric component
$\mathcal D$ --- typically a Slater determinant or a linear combination of determinants ---
and positive Jastrow factor $e^J$.

We consider four localization schemes, beginning with the locality
approximation (LA), which localizes the entire nonlocal operator using the
full trial wavefunction~\cite{mitasNonlocalPseudopotentialsDiffusion1991a}:
\begin{equation}
\hat H_{\mathrm{FN}}^{\mathrm{LA}}
=
\hat H_{\mathrm{FN}}^{\mathrm{loc}}
+\frac{\hat V_{\mathrm{NL}}\Psi_T}{\Psi_T}.
\label{eq:theory-la-hamiltonian}
\end{equation}
The T-move scheme (TM) localizes the sign-violating contributions
$\hat V_{\mathrm{NL}}^{+}$, for which
$\frac{\Psi_T(\mathbf{R}')}{\Psi_T(\mathbf{R})}
\langle \mathbf{R}'|\hat V_{\mathrm{NL}}|\mathbf{R}\rangle>0$,
while retaining the remaining $\hat V_{\mathrm{NL}}^{-}$ nonlocal
transitions~\cite{casulaLocalityApproximationStandard2006}:
\begin{equation}
\hat H_{\mathrm{FN}}^{\mathrm{TM}}
=
\hat H_{\mathrm{FN}}^{\mathrm{loc}}
+\hat V_{\mathrm{NL}}^{-}
+\frac{\hat V_{\mathrm{NL}}^{+}\Psi_T}{\Psi_T},
\label{eq:theory-tm-hamiltonian}
\end{equation}
An advantage of TM (and later DTM) is that, in the converged time-step limit, it
preserves an upper bound to the ground-state energy of the underlying
pseudopotential Hamiltonian~\cite{casulaLocalityApproximationStandard2006,zenNewSchemeFixed2019}.
The determinant locality approximation (DLA) instead uses only the
antisymmetric component $\mathcal D$ in the localization~\cite{zenNewSchemeFixed2019}:
\begin{equation}
\hat H_{\mathrm{FN}}^{\mathrm{DLA}}
=
\hat H_{\mathrm{FN}}^{\mathrm{loc}}
+\frac{\hat V_{\mathrm{NL}}\mathcal D}{\mathcal D}.
\label{eq:theory-dla-hamiltonian}
\end{equation}
The determinant T-move scheme (DTM) applies the same replacement to the
localized part of TM~\cite{zenNewSchemeFixed2019,dellapiaReproducibilityFixednodeDiffusion2025}:
\begin{equation}
\hat H_{\mathrm{FN}}^{\mathrm{DTM}}
=
\hat H_{\mathrm{FN}}^{\mathrm{loc}}
+\hat V_{\mathrm{NL}}^{-}
+\frac{\hat V_{\mathrm{NL}}^{+}\mathcal D}{\mathcal D}.
\label{eq:theory-dtm-hamiltonian}
\end{equation}
At fixed $\mathcal D$ and pseudopotential, both DLA and DTM energies are
independent of the Jastrow factor in the zero-time-step limit, supporting
reproducibility across codes~\cite{zenNewSchemeFixed2019,dellapiaReproducibilityFixednodeDiffusion2025}.
Regardless, across all four localization schemes, there is a localization error associated with each approximation taken.

LRDMC treats the nonlocal part of the ECP similarly to the T-move approach in standard DMC. Therefore, by construction, LRDMC corresponds to DMC with T-moves, while LRDMC with DLA corresponds to DMC with determinant T-moves (DTM). 

\subsection{Jastrow parametrizations}

The positive factor $e^J$ incorporates electronic correlations without
changing the nodes of $\mathcal D$~\cite{foulkesQuantumMonteCarlo2001,drummondJastrowCorrelationFactor2004}.
Typically, $J$ contains electron--nucleus ($en$) and
electron--electron ($ee$) terms, together with $een$ and $eenn$ terms
that correlate two electrons with one or two nuclei:
\[
J=J_{\mathrm{en}}+J_{\mathrm{ee}}+J_{\mathrm{een}}+J_{\mathrm{eenn}} \,.
\]
Implementations of these terms vary across codes, with different functional forms and optimization strategies.
The Jastrow parametrization affects sampling efficiency and finite-time-step errors
and, for LA and TM, the localization error~\cite{krogelMagnitudePseudopotentialLocalization2017, zenNewSchemeFixed2019, dellapiaReproducibilityFixednodeDiffusion2025}.
Additional terms can be included~\cite{lopezriosFrameworkConstructingGeneric2012}, such as three-body $eee$ terms, but these are not considered here.
The $ee$ term is particularly important, as $J_{\mathrm{ee}}$ recovers the majority of the correlation energy.
The leading order behavior of the $ee$ term (and of $en$ in all-electron calculations) is constrained by the Kato cusp conditions~\cite{katoEigenfunctionsManyparticleSystems1957}, which are satisfied by the functional forms considered here.

We first write the common structure of these contributions, with
$x=\mathrm{QP}$ or $\mathrm{TR}$ denoting QMCPACK or TurboRVB, respectively:
\begin{equation}
J_{\mathrm{en}}^x
=\sum_{i=1}^{N}\sum_{I=1}^{N_n}\chi_I^x(\mathbf{r}_{iI}),
\label{eq:jastrow-general-en}
\end{equation}
\begin{equation}
J_{\mathrm{ee}}^x
=\sum_{i<j} u^x(\mathbf{r}_{ij}),
\label{eq:jastrow-general-ee}
\end{equation}
\begin{equation}
J_{\mathrm{een}}^x
=\sum_{i<j} \sum_I^{N_n} f_I^x(\mathbf{r}_{iI},\mathbf{r}_{jI}),
\label{eq:jastrow-general-een}
\end{equation}
\begin{equation}
J_{\mathrm{eenn}}^x
=\sum_{i<j}\sum_{I\ne K}
g_{IK}^x(\mathbf{r}_{iI},\mathbf{r}_{jK},\mathbf{R}_{IK}).
\label{eq:jastrow-general-eenn}
\end{equation}
Here $i,j$ label the $N$ electrons and $I,K$ the $N_n$ nuclei,
with $\mathbf{r}_{iI}=\mathbf{r}_i-\mathbf{R}_I$,
$\mathbf{r}_{ij}=\mathbf{r}_i-\mathbf{r}_j$, and
$\mathbf{R}_{IK}=\mathbf{R}_I-\mathbf{R}_K$.
Lowercase $r$ denotes the magnitude of the corresponding displacement,
and spin indices are omitted for brevity.
The $een$ function can depend explicitly on
$\mathbf{r}_{ij}=\mathbf{r}_{iI}-\mathbf{r}_{jI}$.
%
The code-specific functional forms considered here are summarized in
Table~\ref{tab:jastrow-forms}.

\begin{table}[t]
\caption{Jastrow functional forms used in QMCPACK and TurboRVB in this work.}
\label{tab:jastrow-forms}
\centering
\small
\setlength{\tabcolsep}{5pt}
\renewcommand{\arraystretch}{1.15}
\begin{tabular}{lcc}
\toprule
Term & QMCPACK & TurboRVB \\
\midrule
$J_{\mathrm{en}}$ & B-splines & \shortstack{Orbital basis\\+ cusp functions} \\
\midrule
$J_{\mathrm{ee}}$ & B-splines & Pad\'e / exponential \\
\midrule
$J_{\mathrm{een}}$ & Polynomial & \multirow{2}{*}{Orbital products} \\
\cmidrule{1-2}
$J_{\mathrm{eenn}}$ & None & \\
\bottomrule
\end{tabular}
\end{table}

\subsubsection{Parametrization in QMCPACK (QP)}
QMCPACK~\cite{kimQMCPACKOpenSource2018} commonly uses radial cubic B-splines for the $en$ and $ee$ functions, which are defined on a uniform grid with a smooth cutoff at $r_c$, 
which can be set independently for each term and each nucleus $I$. The $en$ function is expressed as
\begin{equation}
\chi_I^{\mathrm{QP}}(\mathbf{r}_{iI})
=\sum_{k=1}^{L_I} a_k^I B_k^{(3)}(r_{iI}),
\label{eq:jastrow-qmcpack-onebody}
\end{equation}
and the $ee$ function as
\begin{equation}
u^{\mathrm{QP}}(\mathbf{r}_{ij})
=\sum_{k=1}^{L_{ee}} b_k B_k^{(3)}(r_{ij}),
\label{eq:jastrow-qmcpack-twobody}
\end{equation}
where $B_k^{(3)}$ are cubic B-spline basis functions and $a_k^I$ and $b_k$
are variational coefficients.
Its $een$ function instead uses a polynomial in the interparticle
distances~\cite{drummondJastrowCorrelationFactor2004,kimQMCPACKOpenSource2018}:
\begin{equation}
\begin{aligned}
f_I^{\mathrm{QP}}(\mathbf{r}_{iI},\mathbf{r}_{jI})
={}&C_I(r_{iI})C_I(r_{jI})\\
&\times\sum_{\ell,m,n}c_{\ell mn}^I
r_{iI}^{\ell}r_{jI}^{m}r_{ij}^{n},
\end{aligned}
\label{eq:jastrow-qmcpack-threebody}
\end{equation}
where $C_I$ is a smooth cutoff function and the finite polynomial expansion
has variational coefficients $c_{\ell mn}^I$ constrained by
electron-exchange symmetry.
We denote the resulting contributions by $J_{\mathrm{en}}^{\mathrm{spline}}$,
$J_{\mathrm{ee}}^{\mathrm{spline}}$, and $J_{\mathrm{een}}^{\mathrm{poly}}$.
The QMCPACK forms used here omit $J_{\mathrm{eenn}}$.
All the terms discussed above can distinguish between spin channels, with separate variational parameters for same-spin and opposite-spin pairs.

This Jastrow parametrization is similar to the implementation in other QMC packages such as CASINO~\cite{drummondJastrowCorrelationFactor2004}, which uses similar smooth cutoff functions, but with a different polynomial expansion for the $ee$ and $een$ terms.

\subsubsection{Parametrization in TurboRVB (TR)}
TurboRVB~\cite{casulaCorrelatedGeminalWave2004, nakanoTurboRVBManybodyToolkit2020} describes the $ee$ function using either a Pad\'e form
\begin{equation}
u^{\mathrm{TR,pade}}(\mathbf{r}_{ij})
=\frac{r_{ij}}{2(1+b_{\mathrm P}r_{ij})},
\label{eq:jastrow-turborvb-pade}
\end{equation}
or an exponential form
\begin{equation}
u^{\mathrm{TR,exp}}(\mathbf{r}_{ij})
=\frac{1-e^{-b_{\mathrm E}r_{ij}}}{2b_{\mathrm E}},
\label{eq:jastrow-turborvb-exponential}
\end{equation}
where $b_{\mathrm P}$ and $b_{\mathrm E}$ are variational range parameters.
The corresponding terms are $J_{\mathrm{ee}}^{\mathrm{pade}}$ and
$J_{\mathrm{ee}}^{\mathrm{exp}}$; both forms have the opposite-spin
electron--electron cusp slope of $1/2$. 
To describe the $en$, $een$, and $eenn$ functions, TurboRVB typically
uses atom-centered basis functions. 
%
The $en$ function combines these orbitals with a cusp contribution $w_I$:
\begin{equation}
\chi_I^{\mathrm{TR}}(\mathbf{r}_{iI})
=w_I(r_{iI})
+\sum_{\alpha=1}^{L_I}  A_{I\alpha} \, \eta_{I\alpha}(\mathbf{r}_{iI}) 
\,,
\label{eq:jastrow-turborvb-onebody}
\end{equation}
where $\eta_{I\alpha}$ is an orbital centered on nucleus $I$, evaluated at
the relative coordinate $\mathbf{r}_{iI}$, and $A_{I\alpha}$ are variational
coefficients.
The $en$ cusp contribution $w_I(r_{iI})$ was turned off in this study because all TurboRVB calculations were performed with ECPs.
Products of orbitals on the same nucleus describe $een$ correlations:
\begin{equation}
f_I^{\mathrm{TR}}(\mathbf{r}_{iI},\mathbf{r}_{jI})
=\sum_{\alpha=1}^{L_I} \sum_{\beta=1}^{L_I} 
M_{I\alpha,I\beta} \,
\eta_{I\alpha}(\mathbf{r}_{iI}) \, \eta_{I\beta}(\mathbf{r}_{jI}),
\label{eq:jastrow-turborvb-threebody}
\end{equation}
while products on distinct nuclei ($I\neq K$) describe $eenn$ correlations:
\begin{equation}
g_{IK}^{\mathrm{TR}}
(\mathbf{r}_{iI},\mathbf{r}_{jK})
=\sum_{\alpha=1}^{L_I} \sum_{\beta=1}^{L_K} 
M_{I\alpha,K\beta} \,
\eta_{I\alpha}(\mathbf{r}_{iI}) \, \eta_{K\beta}(\mathbf{r}_{jK})
\,.
\label{eq:jastrow-turborvb-fourbody}
\end{equation}
Here $M$ is a symmetric matrix of variational coefficients,
$\mathbf{r}_{iI}=\mathbf{r}_{i}-\mathbf{R}_{I}$, 
$\mathbf{r}_{jI}=\mathbf{r}_{j}-\mathbf{R}_{I}$, and
$\mathbf{r}_{jK}=\mathbf{r}_{j}-\mathbf{R}_{K}$.
We denote the resulting contributions as $J_{\mathrm{en}}^{\mathrm{orb}}$,
$J_{\mathrm{een}}^{\mathrm{orb}}$, and $J_{\mathrm{eenn}}^{\mathrm{orb}}$.

\section{Computational details} \label{sec:computational-details}

\subsubsection{Atomization energies}
We estimated localization errors in the electronic atomization energies of 12 diatomic molecules (labelled in Figure~\ref{fig:localization-schemes}) selected from the W4-17 dataset~\cite{kartonW417DiverseHighconfidence2017}: \ce{H2}, \ce{CH}, \ce{CF}, \ce{NH}, \ce{OH}, \ce{HF}, \ce{N2}, \ce{CO}, \ce{CN}, \ce{NO}, \ce{O2}, and \ce{F2}.
The set spans nonpolar and polar bonds, closed-shell molecules and open-shell radicals, triplet states such as \ce{NH} and \ce{O2}, and strong multiple bonds in \ce{N2}, \ce{CO}, and \ce{CN}.
For the diatomic molecule AB, we define the atomization energy as
\begin{equation}
D_e(\mathrm{AB})=E(\mathrm{A})+E(\mathrm{B})-E(\mathrm{AB}).
\label{eq:atomization-energy}
\end{equation}

\subsubsection{DMC bias in atomization energies}

DMC evaluations of $D_e$ are affected by the FN bias and the finite time-step bias, and when pseudopotentials are used, also by the localization bias.
All these biases benefit from error cancellation in the atomization energy, but the cancellation is not complete, and the remaining biases can be significant.
Time-step errors can be reduced by extrapolation to zero time step or by considering sufficiently small time steps.
FN and localization errors are more difficult to control, and they are the focus of this work.

In all-electron (AE) DMC calculations, the FN bias is the dominant source of error, and it is determined by the quality of the trial wavefunction, particularly by the determinant component $\mathcal D$.
Here we adopt the standard approach of using single-determinant trial wavefunctions generated from DFT calculations, which are known to provide good nodal surfaces for many systems. 
The Jastrow factor does not affect the nodal surface, and therefore it does not affect the FN bias in AE-DMC.

The localization error depends on the determinant and localization scheme and, for LA and TM, also on the Jastrow factor.
%
Thus, for each DFT functional $f$ used to generate the orbitals, we have a corresponding AE-DMC reference $D_e^{\mathrm{AE-DMC}(f)}$ for the atomization energy, and a set of PP-DMC estimates $D_e^{\mathrm{PP-DMC}(f,p,j,l)}$ with different pseudopotentials $p$, Jastrow parametrizations $j$, and localization schemes $l$.
The difference between the two, $\Delta D_e$, depends on the choice of $f$, $p$, $j$, and $l$, but if we set the functional $f$, we can assume that the FN bias is, in first approximation, the same for both AE-DMC and PP-DMC, and the difference is dominated by the localization bias $\Delta_{\mathrm{loc}}$ and the pseudopotential bias.
%
We want to isolate the localization bias from $\Delta D_e$.

Thus, our reference for the PP-DMC estimates of $D_e^{\mathrm{PP-DMC}(f,p,j,l)}$ is
\begin{equation}
D_e^{\mathrm{ref}(f,p)} \equiv
D_e^{\mathrm{AE-DMC}(f)} + \Delta_{\mathrm{PP}}(p),
\label{eq:pp-corrected-reference}
\end{equation}
where $\Delta_{\mathrm{PP}}(p)$ is the CCSD(T) estimate of the bias for pseudopotential $p$ [Eq.~\eqref{eq:pseudopotential-correction}], independent of the localization scheme and Jastrow parametrization.
We estimate the localization error from the deviation from this corrected reference:
\begin{equation}
\widehat{\Delta}_{\mathrm{loc}}
= D_e^{\mathrm{PP-DMC}(f,p,j,l)} - D_e^{\mathrm{ref}(f,p)}.
\label{eq:localization-error-estimate}
\end{equation}

\subsubsection{Setup for DMC calculations}

QMCPACK 4.3.0~\cite{kimQMCPACKOpenSource2018,kentQMCPACKAdvancesDevelopment2020} --- interfaced with the Nexus workflow manager~\cite{krogelNexusModularWorkflow2016} --- calculations used all-electron and correlation-consistent effective core potentials (ccECPs)~\cite{bennettNewGenerationEffective2017,wangNewGenerationEffective2019} with LDA and $\omega$B97M-V~\cite{mardirossianOB97MVCombinatoriallyOptimized2016} determinants, and Burkatzki--Filippi--Dolg (BFD)~\cite{burkatzkiEnergyconsistentPseudopotentialsQuantum2007} and energy-consistent correlated-electron pseudopotentials (eCEPPs)~\cite{trailShapeEnergyConsistent2017} with LDA determinants.
The LDA/ccECP determinants used unrestricted Kohn--Sham orbitals generated with PySCF~\cite{sunPySCFPythonbasedSimulations2018,sunRecentDevelopmentsPySCF2020,sunPythonSimulationsChemistry2026} and the correlation-consistent quintuple-zeta basis augmented with diffuse functions designed for the ccECP (ccecp-aug-cc-pV5Z)~\cite{wangNewGenerationEffective2019}.
%
Jastrow parameters were optimized automatically for each system using representative functional forms and settings close to those recommended for each code.
We considered two QMCPACK Jastrow parametrizations:
\begin{equation}
J^{\mathrm{spline2}}=J_{\mathrm{en}}^{\mathrm{spline}}+J_{\mathrm{ee}}^{\mathrm{spline}},
\label{eq:jastrow-qmcpack-spline2}
\end{equation}
\begin{equation}
J^{\mathrm{spline3}}=J_{\mathrm{en}}^{\mathrm{spline}}+J_{\mathrm{ee}}^{\mathrm{spline}}+J_{\mathrm{een}}^{\mathrm{poly}}.
\label{eq:jastrow-qmcpack-spline3}
\end{equation}
The Jastrows were optimized by variance minimization in VMC with fixed determinants, separately for LA/TM and DLA/DTM.
LA results were obtained at a time step of 0.03 a.u., while TM, DLA, and DTM used 0.003 a.u.; the AE-DMC references used 0.0003 a.u. with both LDA and $\omega$B97M-V determinants.
We plot the time-step convergence and final AE-DMC estimates in Supplementary Section~\SIref{sec:si-ae-estimates}, and the time-step dependence of all four localization schemes in Supplementary Figure~\SIref{fig:si-localization-timestep}.
For LA, calculations were restricted to larger time steps because of numerical instability in the DMC propagation.

To examine Jastrow dependence, we also performed lattice-regularized DMC (LRDMC)~\cite{casulaDiffusionMonteCarlo2005a,casulaSizeconsistentVariationalApproaches2010a} calculations with TurboRVB~\cite{nakanoTurboRVBManybodyToolkit2020} --- interfaced with TurboGenius~\cite{nakanoTurboGeniusPythonSuite2023} --- using the same ccECP/LDA orbital-generation protocol.
We considered three TurboRVB Jastrow parametrizations:
\begin{equation}
J^{\mathrm{pade3}}=J_{\mathrm{en}}^{\mathrm{orb}}+J_{\mathrm{ee}}^{\mathrm{pade}}+J_{\mathrm{een}}^{\mathrm{orb}},
\label{eq:jastrow-turborvb-pade3}
\end{equation}
\begin{equation}
J^{\mathrm{exp3}}=J_{\mathrm{en}}^{\mathrm{orb}}+J_{\mathrm{ee}}^{\mathrm{exp}}+J_{\mathrm{een}}^{\mathrm{orb}},
\label{eq:jastrow-turborvb-exp3}
\end{equation}
\begin{equation}
J^{\mathrm{exp4}}=J_{\mathrm{en}}^{\mathrm{orb}}+J_{\mathrm{ee}}^{\mathrm{exp}}+J_{\mathrm{een}}^{\mathrm{orb}}+J_{\mathrm{eenn}}^{\mathrm{orb}}.
\label{eq:jastrow-turborvb-exp4}
\end{equation}
Their parameters were optimized in VMC with fixed determinants and basis functions.
We performed TM calculations with all three Jastrow parametrizations while DTM was only performed for $J^{\mathrm{exp3}}$, with additional $J^{\mathrm{exp4}}$ and $J^{\mathrm{pade3}}$ checks for \ce{N2} (and atomic N).
We report LRDMC estimates at a conservative lattice spacing of $a=0.10$ bohr.

\begin{figure*}[t]
\centering
\includegraphics[width=\textwidth]{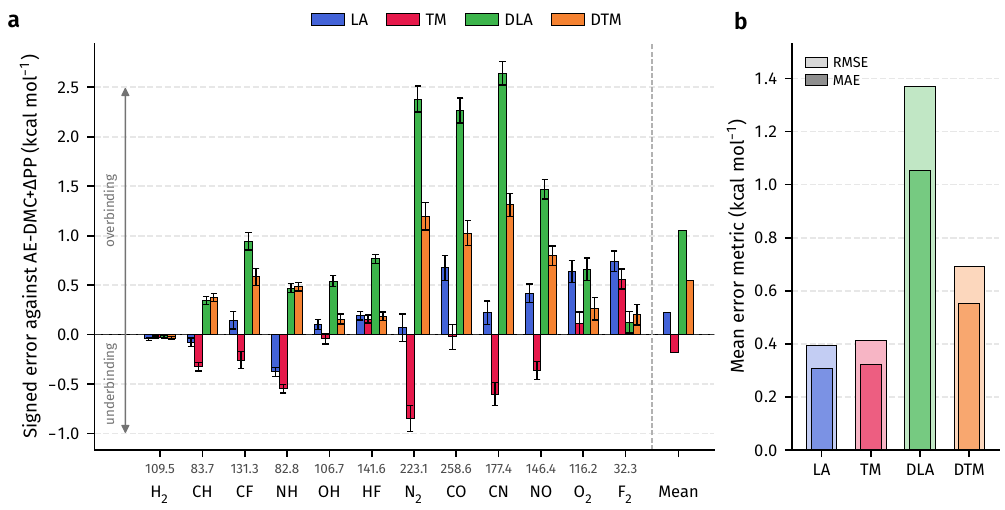}
\caption{Estimated localization errors in QMCPACK LDA/ccECP atomization energies with $J^{\mathrm{spline3}}$.
The reference is AE-DMC+$\Delta_{\mathrm{PP}}$, where $\Delta_{\mathrm{PP}}$ is the pseudopotential error estimated at the CCSD(T) level.
\textbf{a} Signed deviations from this reference for the 12 diatomics and their mean; positive errors indicate overbinding.
Numbers above the molecular labels give the AE-DMC+$\Delta_{\mathrm{PP}}$ atomization energies in \si{\kcalmol}.
\textbf{b} Root-mean-square errors (RMSE, outer bars) and mean absolute errors (MAE, inner bars).
Error bars denote one propagated statistical standard error.
}
\label{fig:localization-schemes}
\end{figure*}

\subsubsection{Estimation of pseudopotential contributions $\Delta_{\mathrm{PP}}$}

For each pseudopotential $p$, we estimated the intrinsic pseudopotential contribution from unrestricted CCSD(T) atomization energies as
\begin{equation}
\Delta_{\mathrm{PP}}(p)
=D_e^{\mathrm{PP\text{-}CCSD(T)}(p)}
-D_e^{\mathrm{AE\text{-}CCSD(T)}}.
\label{eq:pseudopotential-correction}
\end{equation}
These calculations used PySCF~\cite{sunPySCFPythonbasedSimulations2018,sunRecentDevelopmentsPySCF2020} with unrestricted Hartree--Fock (UHF) references, correlating all electrons present in each Hamiltonian.
AE calculations used aug-cc-pwCV$X$Z basis sets for C, N, O, and F and aug-cc-pV$X$Z for H, with $X=\mathrm{Q},5$.
Pseudopotential calculations used the corresponding ccECP-optimized aug-cc-pV$X$Z, BFD-optimized AV$X$Z, and eCEPP-optimized aug-cc-pV$X$Z basis sets.
When calculating atomization energies, the atomic calculations incorporate counterpoise corrections.
The UHF and correlation contributions were extrapolated separately from the QZ and 5Z results to the complete-basis-set limit~\cite{neeseRevisitingAtomicNatural2011}.

\section{Results and Discussion}
\label{sec:results}
\subsection{Comparison of localization approximations}
\label{sec:results-ae-comparison}

Our primary aim is to assess the accuracy of the four localization schemes for atomization energies.
We begin with the QMCPACK LDA/ccECP calculations using $J^{\mathrm{spline3}}$, shown in Figure~\ref{fig:localization-schemes}, with the estimated localization errors defined as the deviation from the reference AE-DMC+$\Delta_{\mathrm{PP}}$.
The total energies and atomization energies are tabulated in Supplementary Section~\SIref{sec:si-localization-errors}.
Positive values indicate overbinding relative to AE-DMC+$\Delta_{\mathrm{PP}}$.
The AE-DMC+$\Delta_{\mathrm{PP}}$ atomization energies, shown above the molecular labels in Figure~\ref{fig:localization-schemes}, range from \SI{32.3}{\kcalmol} for \ce{F2} to \SI{258.6}{\kcalmol} for \ce{CO}.
The spread between localization schemes is only \SI{0.02}{\kcalmol} for \ce{H2}, but reaches $3.23$ and \SI{3.24}{\kcalmol} for \ce{N2} and \ce{CN}, respectively.

Across the 12 molecules, DLA has the largest RMSE, \SI{1.37}{\kcalmol}, followed by DTM at \SI{0.69}{\kcalmol}.
LA and TM have comparable, smaller RMSEs of $0.39$ and \SI{0.41}{\kcalmol}, respectively.
Both determinant schemes overbind 11 of the 12 molecules, with \ce{H2} the sole exception.
The largest estimated errors occur for \ce{N2}, \ce{CO}, and \ce{CN} --- the three systems with the largest atomization energies.
DLA overbinds these molecules by approximately \SIrange[range-phrase={--},range-units=single]{2.3}{2.6}{\kcalmol}, while DTM overbinds them by \SIrange[range-phrase={--},range-units=single]{1.0}{1.3}{\kcalmol}.
Their mean signed errors, \SI[retain-explicit-plus=true]{+1.05}{\kcalmol} for DLA and \SI[retain-explicit-plus=true]{+0.55}{\kcalmol} for DTM, are consequently almost equal to their MAEs.
LA also overbinds nine molecules, giving a mean signed error of \SI[retain-explicit-plus=true]{+0.23}{\kcalmol}.
TM instead underbinds nine molecules, with a mean signed error of \SI{-0.18}{\kcalmol}.

\begin{figure*}[t]
\centering
\includegraphics[width=\textwidth]{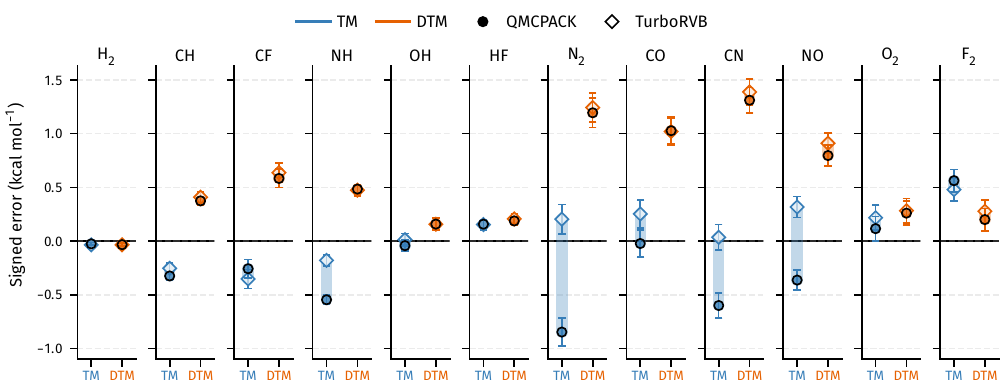}
\caption{Comparison of estimated TM and DTM localization errors from QMCPACK with $J^{\mathrm{spline3}}$ (circles) and TurboRVB with $J^{\mathrm{exp3}}$ (diamonds).
Shaded bands connect the central values from the two codes; blue denotes TM and orange denotes DTM.
QMCPACK uses a time step of 0.003 a.u. and TurboRVB a lattice spacing of $|a|=0.10$ bohr.
All estimates use the same AE-DMC+$\Delta_{\mathrm{PP}}$ reference as Figure~\ref{fig:localization-schemes}, and error bars denote one propagated statistical standard error.}
\label{fig:tmove-reproducibility}
\end{figure*}

Previous comparisons have established the sensitivity of DMC energies to the localization scheme, but agreement between schemes does not by itself establish their accuracy~\cite{krogelMagnitudePseudopotentialLocalization2017}.
Here, AE-DMC references shifted by the CCSD(T) PP correction (to approximately remove the PP bias) provide conditional estimates of the localization errors~\cite{zenNewSchemeFixed2019}.
Changes in the trial wavefunction and nodal surface due to the pseudopotential may also contribute to this difference~\cite{saritasInvestigationQuantumMonte2017}, as discussed later.
We note that although LA has a small RMSE for the present molecules, its variability with trial-wavefunction choices across implementations, reported by \citet{dellapiaReproducibilityFixednodeDiffusion2025}, limits its suitability as a general default.
We also encountered LA instability at smaller time steps, consistent with previous reports~\cite{zenNewSchemeFixed2019}, which can leave possible residual time-step bias.

The aforementioned comparison by \citet{dellapiaReproducibilityFixednodeDiffusion2025} examined all four localization schemes for the water--methane dimer, finding reproducible TM, DLA, and DTM interaction energies.
However, this benchmark is simple with small electronic structure changes involving weak association between closed-shell fragments, resulting in small differences (\SI{\sim 0.2}{\kcalmol}) across TM, DLA, and DTM.
Atomization instead breaks covalent bonds and connects atoms into molecules with different spin states, where cancellation of localization errors cannot be leveraged~\cite{scemamaTamingFixednodeError2020,krogelMagnitudePseudopotentialLocalization2017}.
These larger electronic changes can amplify localization errors, consistent with the larger DLA deviations observed here and the determinant's less flexible approximation to the exact wavefunction compared with a Slater--Jastrow trial wavefunction.
By restricting determinant localization to the sign-violating part of the nonlocal potential~\cite{zenNewSchemeFixed2019}, DTM appears to reduce DLA errors and approaches the accuracy of TM and LA, although an overbinding bias remains.

\subsection{Reproducibility of the T-move approximation}
\label{sec:results-tmove-reproducibility}

Given the good accuracy of TM and its greater stability than LA, we now examine its dependence on the Jastrow parametrization.
Figure~\ref{fig:tmove-reproducibility} compares the QMCPACK $J^{\mathrm{spline3}}$ results with TurboRVB $J^{\mathrm{exp3}}$ results using the same LDA/ccECP determinant.
The TM differences are below \SI{0.25}{\kcalmol} for \ce{H2}, \ce{CH}, \ce{CF}, \ce{OH}, \ce{HF}, \ce{O2}, and \ce{F2}, but reach \SI{1.05}{\kcalmol} for \ce{N2}.
Other nitrogen-containing molecules also show larger discrepancies: $0.63$, $0.68$, and \SI{0.37}{\kcalmol} for \ce{CN}, \ce{NO}, and \ce{NH}, respectively.
The dominant differences appear between codes, suggesting sensitivity to their distinct choices of Jastrow functional form.
Supplementary Section~\SIref{sec:si-jastrow-effects} shows relatively small variations between $J^{\mathrm{spline2}}$ and $J^{\mathrm{spline3}}$ in QMCPACK and among $J^{\mathrm{exp3}}$, $J^{\mathrm{pade3}}$, and $J^{\mathrm{exp4}}$ in TurboRVB.
For \ce{N2}, the central values span \SI{0.35}{\kcalmol} within QMCPACK and \SI{0.29}{\kcalmol} within TurboRVB, both smaller than the \SI{1.05}{\kcalmol} difference between $J^{\mathrm{spline3}}$ and $J^{\mathrm{exp3}}$.

For DTM, the atomization energies from the two codes agree within \SI{0.12}{\kcalmol} for all 12 molecules.
The mean absolute difference between codes is \SI{0.04}{\kcalmol} for DTM, compared with \SI{0.29}{\kcalmol} for TM.
The largest difference is \SI[separate-uncertainty=true,separate-uncertainty-units=single]{0.115(56)}{\kcalmol} for \ce{NO} and only \SI{0.049}{\kcalmol} for \ce{N2}.
Supplementary Figure~\SIref{fig:si-n2-jastrows} further compares the Jastrow variants for \ce{N2} across TurboRVB and QMCPACK: the five DTM estimates span \SI{0.23}{\kcalmol}, compared with \SI{1.06}{\kcalmol} for the five TM estimates.
For DTM, we expect that remaining differences can reflect statistical sampling and finite-time-step or finite-lattice-spacing effects.

Previous studies have shown that the number of variational Jastrow parameters and how the Jastrow factor is optimized can significantly affect TM predictions~\cite{doblhoff-dierQuantumMonteCarlo2017b,krogelMagnitudePseudopotentialLocalization2017}.
Reflecting the practical need for straightforward and reproducible DMC protocols, we aimed to use representative Jastrow forms with settings close to those recommended for each code.
Although extensive tuning of individual systems may improve TM reproducibility, it is undesirable as DMC moves towards exascale computing~\cite{kentQMCPACKAdvancesDevelopment2020} and the generation of large datasets for machine-learning models~\cite{huangDMCAccuracyChemical2023,khanQuantumMechanicalDataset2025}.
The reduced Jastrow sensitivity of DTM is therefore valuable in these cases for a consistent protocol across systems.

\subsection{Robustness to determinant and pseudopotential choices}
\label{sec:results-nodal-dependence}

\begin{figure*}[t]
\centering
\includegraphics[width=\textwidth]{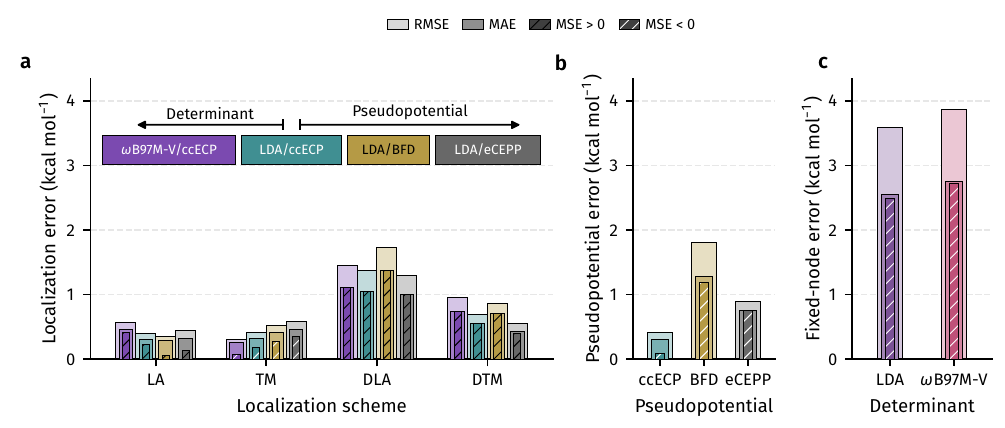}
\caption{Localization, pseudopotential, and fixed-node error metrics for the atomization energies of 12 diatomics.
In all panels, light outer bars show the root-mean-square error (RMSE), darker inner bars show the mean absolute error (MAE), and hatched bars show the magnitude of the mean signed error (MSE), with black and white hatching for positive and negative values, respectively.
\textbf{a} Localization errors estimated in QMCPACK using Eq.~\eqref{eq:localization-error-estimate} with the matching orbital functional and pseudopotential correction.
The time step is 0.03 a.u. for LA and 0.003 a.u. for TM, DLA, and DTM.
\textbf{b} Pseudopotential errors $\Delta_{\mathrm{PP}}$ for ccECP, BFD, and eCEPP, estimated as the PP minus AE atomization energies at the counterpoise-corrected UCCSD(T)/CBS level [Eq.~\eqref{eq:pseudopotential-correction}].
\textbf{c} Fixed-node errors estimated by subtracting the nonrelativistic, clamped-nuclei W4-17 benchmark atomization energies~\cite{kartonW417DiverseHighconfidence2017,semidalasW4LLeveragingCoupledCluster2024} from AE-DMC results for LDA and $\omega$B97M-V determinants at a time step of 0.0003 a.u.}
\label{fig:nodal-dependence}
\end{figure*}

In the zero-time-step limit, the deviation of a PP-DMC atomization energy from the exact all-electron value contains contributions from the localization, pseudopotential, and fixed-node approximations.
For AE-DMC, only the fixed-node contribution remains in this limit.
Our localization-error estimates assume that, for a given (DFT) orbital functional, the fixed-node error in the atomization energy changes little between the AE and PP Hamiltonians.
To test the robustness of the scheme comparison, we compare ccECP, BFD, and eCEPP with LDA determinants, then keep ccECP fixed and replace LDA with $\omega$B97M-V, which includes range-separated exact exchange and nonlocal dispersion~\cite{mardirossianOB97MVCombinatoriallyOptimized2016}.
Each comparison uses the AE-DMC reference for the same orbital functional and the corresponding pseudopotential correction.

Figure~\ref{fig:nodal-dependence}a compares the MAE, RMSE, and MSE across these choices; the underlying atomization energies and metrics are tabulated in Supplementary Section~\SIref{sec:si-nodal-dependence}.
DLA has the largest MAE and RMSE for every choice, with RMSEs from $1.30$ to \SI{1.73}{\kcalmol}.
DTM generally has the next-largest errors, while LA and TM have comparable performance.
For DLA and DTM, the positive MSE is close to the MAE, indicating predominantly overestimated atomization energies.
LA and TM show mixed error signs, with LA tending to overbind and TM to underbind.
This qualitative pattern persists across the choices tested, although differences in fixed-node errors, uncertainty in the CCSD(T) correction, and residual numerical biases may still affect the estimated localization errors.

The intrinsic pseudopotential error can exceed the localization error depending on the choice of pseudopotential.
In Figure~\ref{fig:nodal-dependence}b, the pseudopotential RMSEs between PP-CCSD(T) and AE-CCSD(T) are $1.80$, $0.90$, and \SI{0.41}{\kcalmol} for BFD, eCEPP, and ccECP, respectively.
For both BFD and eCEPP, these values exceed the corresponding localization RMSEs for LA, TM, and DTM.
On the other hand, the magnitude of the ccECP error remains below \SI{1}{\kcalmol} for all 12 diatomics.
The pseudopotential corrections indicate weaker binding for all 12 eCEPP cases and 10 of the 12 BFD cases, while the ccECP corrections have both signs.

Figure~\ref{fig:nodal-dependence}c puts these errors in perspective by comparing AE-DMC with CCSDTQ56 references~\cite{kartonW417DiverseHighconfidence2017,semidalasW4LLeveragingCoupledCluster2024} with two different DFT nodal surfaces.
The estimated fixed-node RMSEs are \SI{3.59}{\kcalmol} with a LDA nodal surface and \SI{3.87}{\kcalmol} for a $\omega$B97M-V nodal surface, larger than all the pseudopotential and localization RMSEs in Figure~\ref{fig:nodal-dependence}.

Where the fixed-node and pseudopotential contributions are negative (underbinding), they can partially cancel the positive mean localization errors of DLA and DTM (overbinding).
Consequently, when these schemes are assessed only by their total deviation from the exact reference, without separating the error contributions, this cancellation can make their overall errors appear smaller.
Separating these contributions is therefore essential to assess the accuracy of each approximation and to avoid mistaking fortuitous error cancellation for reliable agreement with the exact reference.

\section{Conclusions}
\label{sec:conclusions}

Practical DMC calculations with nonlocal pseudopotentials require localization approximations that introduce uncontrolled errors.
We have systematically assessed these errors for the locality approximation (LA), T-moves (TM), and their determinant counterparts (DLA and DTM) using atomization energies of 12 diatomics.
We estimate these errors using all-electron DMC references corrected for intrinsic pseudopotential effects at the CCSD(T) level.
We find that, despite its reproducibility, DLA yields large deviations from the corrected references, which we attribute to the Slater determinant being a less flexible approximation to the exact fixed-node wavefunction when compared with a Slater--Jastrow trial used in e.g., LA or TM.
It remains a useful choice for noncovalent interactions involving smaller electronic changes~\cite{al-hamdaniInteractionsLargeMolecules2021,huangAccuracyDiffusionQuantum2025}.
LA performs well, but we observed instabilities consistent with previous reports~\cite{zenNewSchemeFixed2019,zhouQuantumMonteCarlo2022}, not to mention previously reported~\cite{dellapiaReproducibilityFixednodeDiffusion2025} reproducibility challenges.

We recommend TM or DTM for future simulations.
TM offers accuracy comparable to LA with greater stability, but shows differences between codes that appear linked to their choices of Jastrow functional form.
DTM provides reproducibility across codes and Jastrow choices while maintaining close agreement with the corrected references for the present molecules.
Comparisons between schemes with the same PP and nodes cancel the common reference uncertainty, whereas the magnitudes of the estimated localization errors remain subject to the systematic contributions identified above.
These findings guide future choices of localization scheme, particularly for consistent and reproducible workflows that generate large DMC datasets for applications such as machine learning.

\section{Acknowledgments}
The Flatiron Institute is a division of the Simons Foundation.
K.N. acknowledges financial support from the MEXT Leading Initiative for Excellent Young Researchers (Grant No.~JPMXS0320220025).
D.A. and A.Z. acknowledge support from Leverhulme Trust (Grant No.~RPG-2020-038).
D.A. and A.Z. also acknowledge support from the European Union under NextGenerationEU (projects 20222FXZ33 and P2022MC742).
This work used the ARCHER2 UK National Supercomputing Service (\url{https://www.archer2.ac.uk}).

\section{Data availability}

The GitHub repository for the data underlying this study can be found at \url{https://github.com/benshi97/Data_Localization}.

\bibliography{references.bib}

\end{document}


\author{Benjamin X. Shi}
\email{mail@benjaminshi.com}
\affiliation{Initiative for Computational Catalysis, Flatiron Institute, 160 5th Avenue, New York, NY 10010, USA}
\author{Kousuke Nakano}
\affiliation{Center for Basic Research on Materials (CBRM), National Institute for Materials Science (NIMS), 1-2-1 Sengen, Tsukuba, Ibaraki 305-0047, Japan}
\author{Dario Alf{\`e}}
\affiliation{Dipartimento di Fisica Ettore Pancini, Universit\`a di Napoli Federico II, Monte S. Angelo, I-80126 Napoli, Italy}
\affiliation{Department of Earth Sciences, University College London, Gower Street, London WC1E 6BT, United Kingdom}
\affiliation{Thomas Young Centre and London Centre for Nanotechnology, 17-19 Gordon Street, London WC1H 0AH, United Kingdom}
\author{Andrea Zen}
\email{andrea.zen@unina.it}
\affiliation{Dipartimento di Fisica Ettore Pancini, Universit\`a di Napoli Federico II, Monte S. Angelo, I-80126 Napoli, Italy}
\affiliation{Department of Earth Sciences, University College London, Gower Street, London WC1E 6BT, United Kingdom}

\title{Supplementary information: Pseudopotential localization errors in diffusion quantum Monte Carlo atomization energies}
\date{\today}

\maketitle

\tableofcontents

\newpage
All data is available on GitHub at \url{https://github.com/benshi97/Data_Localization}.
Throughout the text, localization-error estimates are deviations from AE-DMC+$\Delta_{\rm PP}$, with the matching orbital functional and pseudopotential-specific CCSD(T) correction, as defined in the main text.
They assume a small PP--AE difference in fixed-node atomization-energy errors, accurate CCSD(T) corrections, and negligible residual numerical biases.
Reported uncertainties describe statistical sampling only; uncertainty in the PP correction and other systematic contributions are not included.

\section{AE-DMC final estimates}
\label{sec:si-ae-estimates}

\subsection{Final estimate with PP correction}
\label{sec:si-ae-pp-correction}

\begin{table*}[htbp]
\centering
\footnotesize
\setlength{\tabcolsep}{3pt}
\caption{\label{tab:atomization_ae_pp_correction}LDA AE-DMC atomization energies $D_e$ at $\tau=0.0003$ Ha$^{-1}$ for the 12 diatomics, together with pseudopotential corrections $\Delta_{\rm PP}$ and corrected references $D_e^{\rm corr}=D_e^{\rm AE-DMC}+\Delta_{\rm PP}$ for the ccECP, eCEPP, and BFD pseudopotentials. All energies are in \printkcalmol{}. Corrections are the counterpoise-corrected PP minus all-electron UCCSD(T)/CBS atomization energies from the QZ/5Z extrapolation described in the main text. Uncertainties are one propagated statistical standard error of AE-DMC, treating $\Delta_{\rm PP}$ as fixed; systematic uncertainty in the correction is not included.}
\begin{adjustbox}{max width=1.0\textwidth}
\begin{tabular}{lrrrrrrr}
\toprule
 & AE-DMC & \multicolumn{2}{c}{ccECP} & \multicolumn{2}{c}{eCEPP} & \multicolumn{2}{c}{BFD} \\ \cmidrule(lr){2-2}\cmidrule(lr){3-4}\cmidrule(lr){5-6}\cmidrule(lr){7-8}
 & $D_e$ & $\Delta_{\rm PP}$ & $D_e^{\rm corr}$ & $\Delta_{\rm PP}$ & $D_e^{\rm corr}$ & $\Delta_{\rm PP}$ & $D_e^{\rm corr}$ \\
\midrule
H$_2$ & $109.51\pm0.01$ & $0.00$ & $109.51\pm0.01$ & $-0.05$ & $109.47\pm0.01$ & $0.41$ & $109.93\pm0.01$ \\
CH & $83.70\pm0.04$ & $-0.01$ & $83.68\pm0.04$ & $-0.39$ & $83.31\pm0.04$ & $-0.64$ & $83.06\pm0.04$ \\
CF & $131.74\pm0.08$ & $-0.40$ & $131.34\pm0.08$ & $-1.38$ & $130.36\pm0.08$ & $-0.53$ & $131.21\pm0.08$ \\
NH & $82.75\pm0.04$ & $0.09$ & $82.84\pm0.04$ & $-0.45$ & $82.30\pm0.04$ & $-1.54$ & $81.21\pm0.04$ \\
OH & $107.05\pm0.05$ & $-0.34$ & $106.71\pm0.05$ & $-0.26$ & $106.79\pm0.05$ & $-2.82$ & $104.22\pm0.05$ \\
HF & $142.01\pm0.04$ & $-0.38$ & $141.63\pm0.04$ & $-0.53$ & $141.47\pm0.04$ & $-4.87$ & $137.13\pm0.04$ \\
N$_2$ & $222.41\pm0.13$ & $0.68$ & $223.09\pm0.13$ & $-1.74$ & $220.67\pm0.13$ & $-1.14$ & $221.27\pm0.13$ \\
CO & $258.28\pm0.12$ & $0.33$ & $258.61\pm0.12$ & $-0.67$ & $257.61\pm0.12$ & $-0.62$ & $257.66\pm0.12$ \\
CN & $177.23\pm0.11$ & $0.21$ & $177.44\pm0.11$ & $-1.38$ & $175.85\pm0.11$ & $-1.04$ & $176.19\pm0.11$ \\
NO & $146.56\pm0.09$ & $-0.21$ & $146.35\pm0.09$ & $-0.91$ & $145.65\pm0.09$ & $-1.00$ & $145.56\pm0.09$ \\
O$_2$ & $117.17\pm0.11$ & $-0.97$ & $116.20\pm0.11$ & $-0.62$ & $116.55\pm0.11$ & $-0.57$ & $116.60\pm0.11$ \\
F$_2$ & $32.30\pm0.10$ & $-0.04$ & $32.26\pm0.10$ & $-0.65$ & $31.65\pm0.10$ & $0.11$ & $32.41\pm0.10$ \\
\bottomrule
\end{tabular}
\end{adjustbox}

\end{table*}

\subsection{Time-step convergence}
\label{sec:si-ae-timestep}

\begin{figure}[H]
\centering
\includegraphics[width=\textwidth]{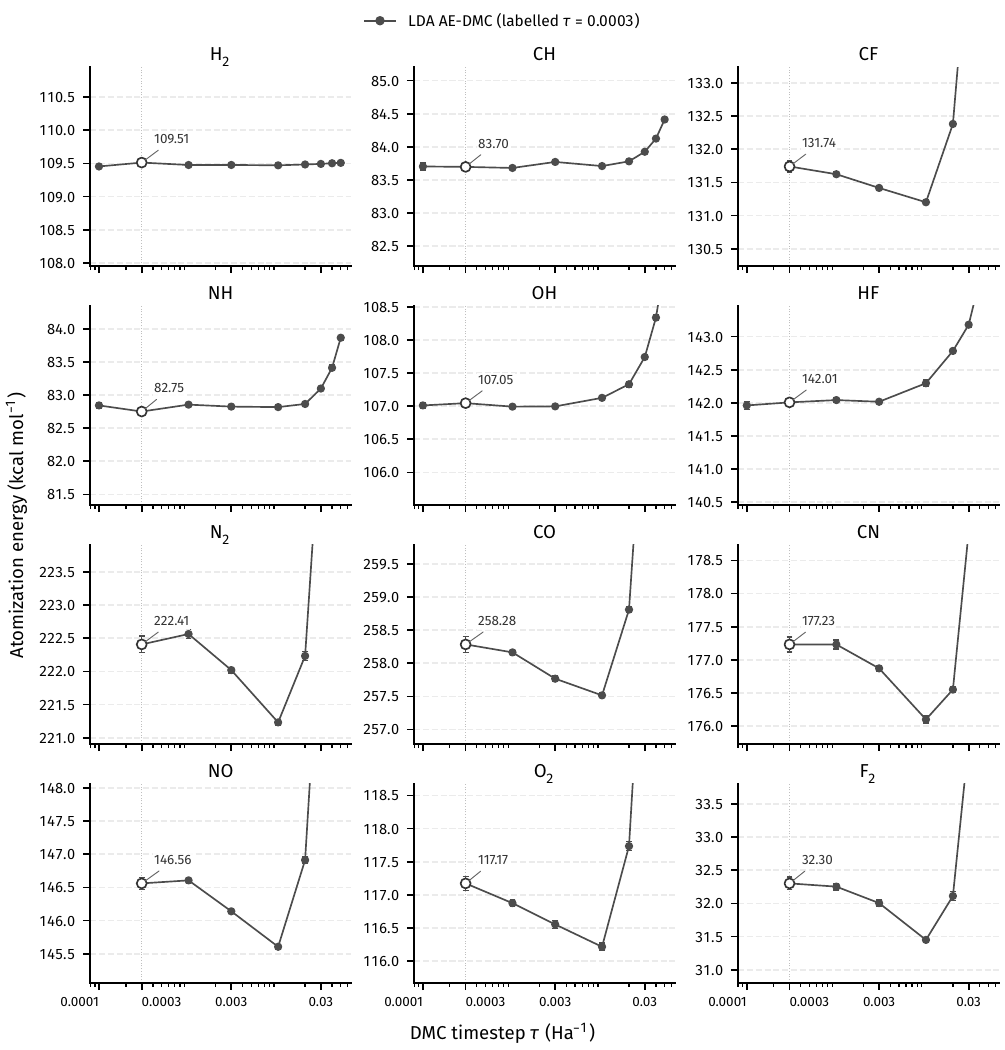}
\caption{Time-step dependence of LDA AE-DMC atomization energies for the 12 diatomics.
Error bars denote one propagated statistical standard error.
}
\label{fig:si-ae-timestep}
\end{figure}

\clearpage
\section{Estimated localization errors}
\label{sec:si-localization-errors}

\subsection{Time-step convergence}
\label{sec:si-localization-timestep}

\begin{figure}[H]
\centering
\includegraphics[width=\textwidth]{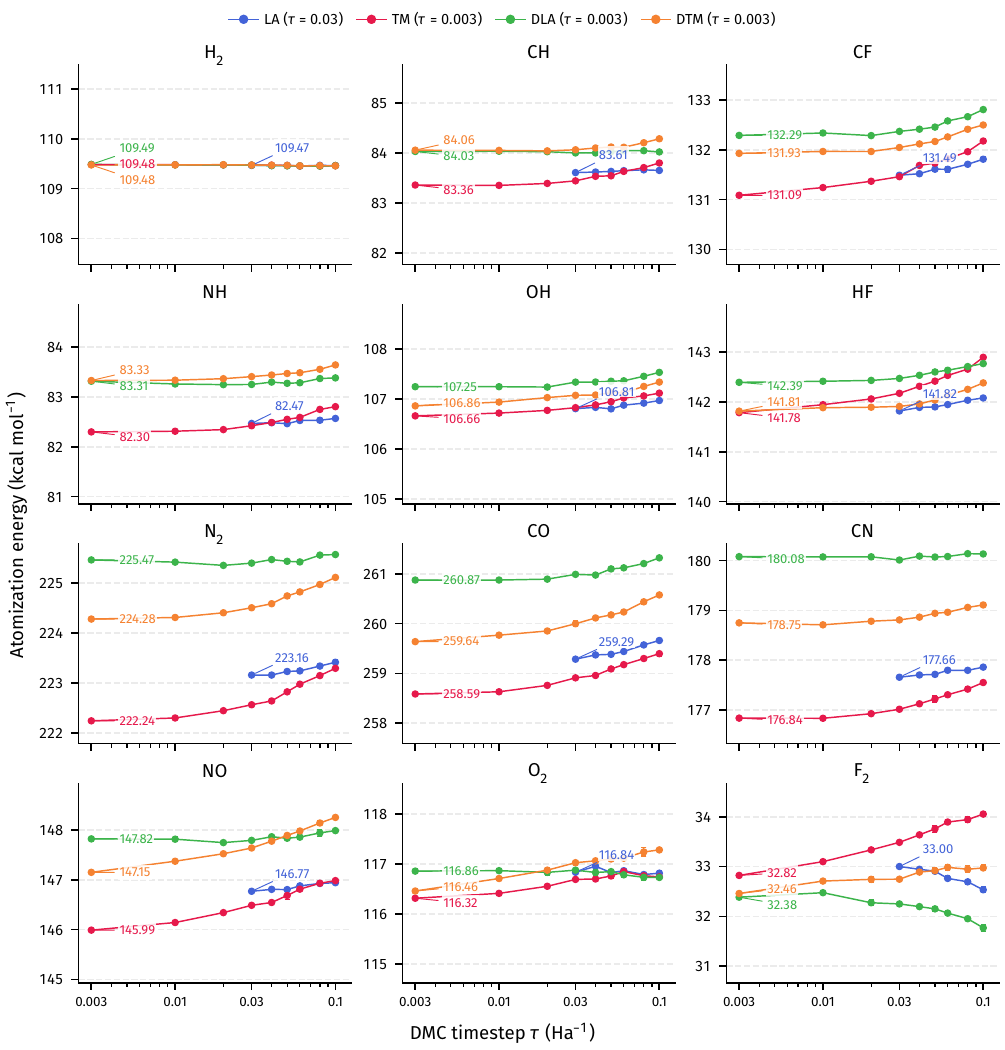}
\caption{Time-step dependence of QMCPACK LDA/ccECP atomization energies for LA, TM, DLA, and DTM.
LA results are shown for $\tau\ge0.03$~Ha$^{-1}$.
Error bars denote one propagated statistical standard error.
}
\label{fig:si-localization-timestep}
\end{figure}

\clearpage
\subsection{Atomization energy estimates}
\label{sec:si-localization-atomization}

\begin{table}[htbp]
\centering
\footnotesize
\caption{\label{tab:atomization_localization_ldaccecp}QMCPACK LDA/ccECP atomization energies for the LA, TM, DLA, and DTM localization schemes, in \printkcalmol{}. The time steps are $\tau=0.03$ Ha$^{-1}$ for LA and $0.003$ Ha$^{-1}$ for the other schemes. Uncertainties are one propagated statistical standard error.}
\begin{adjustbox}{max width=1.0\textwidth}
\begin{tabular}{lrrrr}
\toprule
 & \shortstack{LA\\$\tau=0.03$} & \shortstack{TM\\$\tau=0.003$} & \shortstack{DLA\\$\tau=0.003$} & \shortstack{DTM\\$\tau=0.003$} \\
\midrule
H$_2$ & $109.47\pm0.01$ & $109.48\pm0.00$ & $109.49\pm0.00$ & $109.48\pm0.01$ \\
CH & $83.61\pm0.02$ & $83.36\pm0.02$ & $84.03\pm0.02$ & $84.06\pm0.02$ \\
CF & $131.49\pm0.04$ & $131.09\pm0.02$ & $132.29\pm0.03$ & $131.93\pm0.03$ \\
NH & $82.47\pm0.02$ & $82.30\pm0.01$ & $83.31\pm0.03$ & $83.33\pm0.02$ \\
OH & $106.81\pm0.02$ & $106.66\pm0.02$ & $107.25\pm0.02$ & $106.86\pm0.02$ \\
HF & $141.82\pm0.02$ & $141.78\pm0.02$ & $142.39\pm0.03$ & $141.81\pm0.02$ \\
N$_2$ & $223.16\pm0.05$ & $222.24\pm0.03$ & $225.47\pm0.03$ & $224.28\pm0.06$ \\
CO & $259.29\pm0.03$ & $258.59\pm0.03$ & $260.87\pm0.03$ & $259.64\pm0.03$ \\
CN & $177.66\pm0.03$ & $176.84\pm0.03$ & $180.08\pm0.03$ & $178.75\pm0.03$ \\
NO & $146.77\pm0.03$ & $145.99\pm0.02$ & $147.82\pm0.04$ & $147.15\pm0.04$ \\
O$_2$ & $116.84\pm0.04$ & $116.32\pm0.04$ & $116.86\pm0.05$ & $116.46\pm0.04$ \\
F$_2$ & $33.00\pm0.04$ & $32.82\pm0.04$ & $32.38\pm0.05$ & $32.46\pm0.04$ \\
\bottomrule
\end{tabular}
\end{adjustbox}

\end{table}

\clearpage
\subsection{Total energies}
\label{sec:si-localization-total}

\begin{table*}[htbp]
\centering
\footnotesize
\setlength{\tabcolsep}{3pt}
\renewcommand{\arraystretch}{0.65}
\caption{\label{tab:total_ldaccecp}QMCPACK LDA total energies $E$ (Ha) and local-energy variances $\sigma^2$ (Ha$^2$) for AE-DMC and ccECP localization schemes across the 12 diatomics and the C, N, O, and F atoms. AE-DMC uses $\tau=0.0003$ Ha$^{-1}$, LA uses $0.03$ Ha$^{-1}$, and TM, DLA, and DTM use $0.003$ Ha$^{-1}$. Parentheses give one standard error in the last digits.}
\begin{adjustbox}{max width=1.0\textwidth}
\begin{tabular}{lrrrrrr}
\toprule
 & Quantity & AE-DMC & LA & TM & DLA & DTM \\
\midrule
C & $E$ & $-37.830332(45)$ & $-5.405522(16)$ & $-5.405057(22)$ & $-5.403193(21)$ & $-5.399791(19)$ \\
 & $\sigma^2$ & $0.209560(81)$ & $0.061855(62)$ & $0.062250(29)$ & $0.047185(17)$ & $0.054884(43)$ \\
N & $E$ & $-54.576636(57)$ & $-9.755909(16)$ & $-9.755428(15)$ & $-9.754872(22)$ & $-9.748488(12)$ \\
 & $\sigma^2$ & $0.41504(49)$ & $0.09322(32)$ & $0.094596(30)$ & $0.09172(12)$ & $0.098212(47)$ \\
O & $E$ & $-75.052528(51)$ & $-15.871271(16)$ & $-15.870231(28)$ & $-15.874428(29)$ & $-15.864843(17)$ \\
 & $\sigma^2$ & $0.69581(34)$ & $0.18427(23)$ & $0.19309(10)$ & $0.20929(13)$ & $0.23269(11)$ \\
F & $E$ & $-99.718522(34)$ & $-24.183734(18)$ & $-24.181959(16)$ & $-24.188904(30)$ & $-24.175183(27)$ \\
 & $\sigma^2$ & $1.16769(47)$ & $0.28289(22)$ & $0.29440(15)$ & $0.35869(21)$ & $0.38371(19)$ \\
H$_2$ & $E$ & $-1.174519(19)$ & $-1.174445(12)$ & $-1.1744716(70)$ & $-1.1744754(48)$ & $-1.174460(12)$ \\
 & $\sigma^2$ & $0.0095645(35)$ & $0.0067280(13)$ & $0.00672708(42)$ & $0.0067270(11)$ & $0.0067269(14)$ \\
CH & $E$ & $-38.463713(36)$ & $-6.038760(27)$ & $-6.037896(21)$ & $-6.037105(19)$ & $-6.033745(22)$ \\
 & $\sigma^2$ & $0.23950(11)$ & $0.073777(75)$ & $0.075292(36)$ & $0.062008(40)$ & $0.07705(12)$ \\
CF & $E$ & $-137.75880(12)$ & $-29.798799(51)$ & $-29.795916(26)$ & $-29.802912(35)$ & $-29.785214(27)$ \\
 & $\sigma^2$ & $1.6456(11)$ & $0.40246(30)$ & $0.41393(19)$ & $0.47095(15)$ & $0.51040(35)$ \\
NH & $E$ & $-55.208507(27)$ & $-10.387328(27)$ & $-10.386576(16)$ & $-10.387642(36)$ & $-10.381280(27)$ \\
 & $\sigma^2$ & $0.44850(30)$ & $0.114907(96)$ & $0.11846(20)$ & $0.119544(78)$ & $0.13492(17)$ \\
OH & $E$ & $-75.723116(59)$ & $-16.541480(27)$ & $-16.540208(15)$ & $-16.545337(24)$ & $-16.535140(17)$ \\
 & $\sigma^2$ & $0.73931(30)$ & $0.20372(12)$ & $0.21219(97)$ & $0.235724(95)$ & $0.25937(16)$ \\
HF & $E$ & $-100.444825(49)$ & $-24.909736(29)$ & $-24.907907(21)$ & $-24.915821(29)$ & $-24.901179(17)$ \\
 & $\sigma^2$ & $1.2627(69)$ & $0.29942(37)$ & $0.30946(11)$ & $0.38098(12)$ & $0.40218(32)$ \\
N$_2$ & $E$ & $-109.50770(17)$ & $-19.867443(81)$ & $-19.865018(28)$ & $-19.869052(28)$ & $-19.854393(86)$ \\
 & $\sigma^2$ & $1.3138(12)$ & $0.29319(14)$ & $0.299897(64)$ & $0.30633(83)$ & $0.34736(22)$ \\
CO & $E$ & $-113.29446(18)$ & $-21.689993(34)$ & $-21.687374(37)$ & $-21.693350(32)$ & $-21.678395(34)$ \\
 & $\sigma^2$ & $1.3498(16)$ & $0.31422(23)$ & $0.32202(12)$ & $0.34139(13)$ & $0.38283(16)$ \\
CN & $E$ & $-92.68941(17)$ & $-15.444550(44)$ & $-15.442297(37)$ & $-15.445041(29)$ & $-15.433138(44)$ \\
 & $\sigma^2$ & $1.05153(84)$ & $0.225885(71)$ & $0.230071(98)$ & $0.22571(13)$ & $0.25806(13)$ \\
NO & $E$ & $-129.86272(12)$ & $-25.861069(45)$ & $-25.858306(20)$ & $-25.864865(55)$ & $-25.847827(65)$ \\
 & $\sigma^2$ & $1.58816(94)$ & $0.38416(22)$ & $0.393625(95)$ & $0.41954(31)$ & $0.47118(13)$ \\
O$_2$ & $E$ & $-150.29178(13)$ & $-31.928734(48)$ & $-31.925824(28)$ & $-31.935084(45)$ & $-31.915279(51)$ \\
 & $\sigma^2$ & $1.80857(83)$ & $0.46872(19)$ & $0.48140(12)$ & $0.52389(33)$ & $0.58259(20)$ \\
F$_2$ & $E$ & $-199.48852(14)$ & $-48.420056(61)$ & $-48.416222(48)$ & $-48.429416(57)$ & $-48.402091(35)$ \\
 & $\sigma^2$ & $2.5467(12)$ & $0.66752(82)$ & $0.68753(26)$ & $0.79983(18)$ & $0.86925(19)$ \\
\bottomrule
\end{tabular}
\end{adjustbox}

\end{table*}

\clearpage
\section{Jastrow effect on TM estimates}
\label{sec:si-jastrow-effects}

\subsection{Functional form dependence}
\label{sec:si-jastrow-functional-form}

\begin{figure}[H]
\centering
\includegraphics[width=\textwidth]{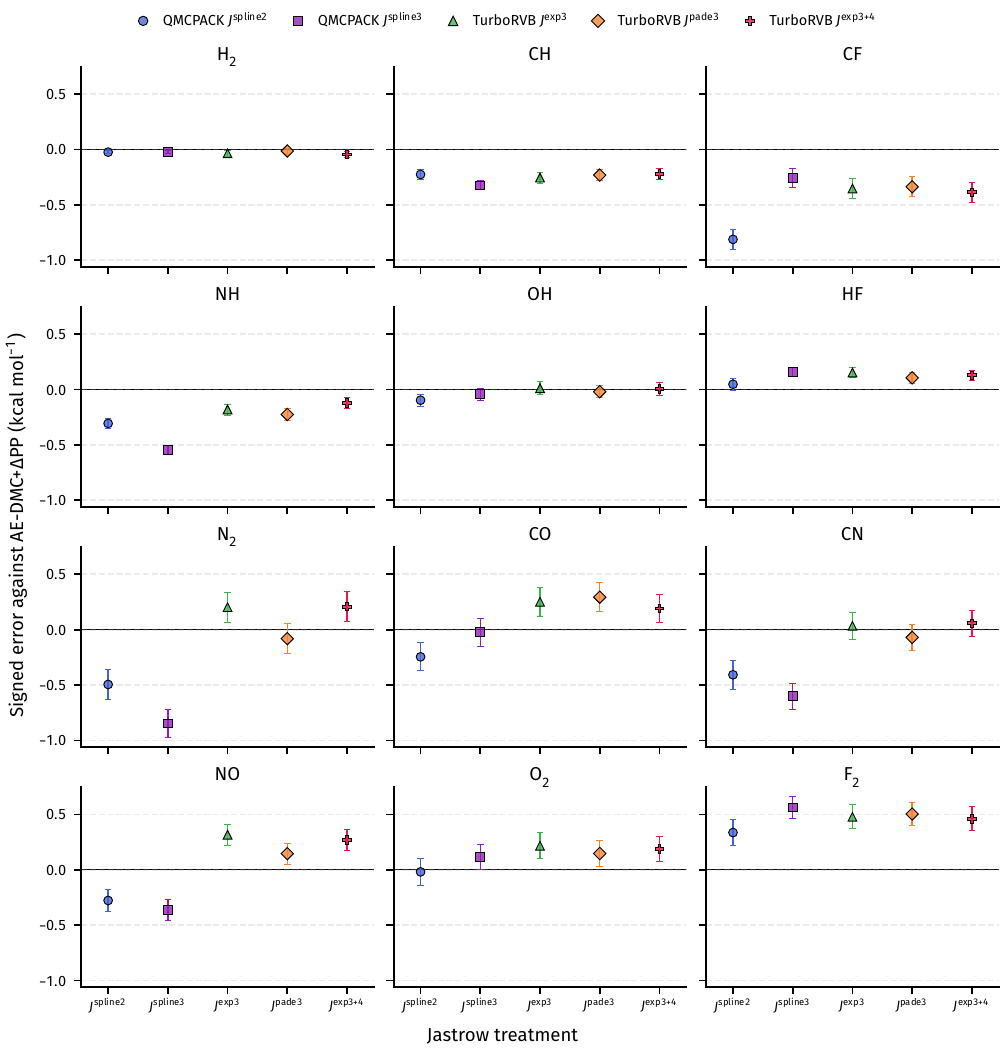}
\caption{Estimated TM localization errors for the 12 diatomics with LDA/ccECP determinants across two QMCPACK and three TurboRVB Jastrow forms.
Errors are relative to AE-DMC+$\Delta_{\mathrm{PP}}$; the $J^{\mathrm{exp3+4}}$ labels correspond to $J^{\mathrm{exp4}}$ in the main text.
Error bars denote one propagated statistical standard error.
}
\label{fig:si-tm-jastrows}
\end{figure}

\clearpage
\begin{table*}[htbp]
\centering
\footnotesize
\setlength{\tabcolsep}{2pt}
\caption{\label{tab:atomization_tm_jastrow_ldaccecp}LDA/ccECP TM atomization energies for the 12 diatomics with QMCPACK ($J^{\rm spline2}$ and $J^{\rm spline3}$) and TurboRVB ($J^{\rm exp3}$, $J^{\rm pade3}$, and $J^{\rm exp4}$) Jastrow treatments, in \printkcalmol{}. Uncertainties are one propagated statistical standard error. We report the range across each code's Jastrow treatments and the inter-code difference $\Delta D_e=D_e^{\rm TurboRVB,exp3}-D_e^{\rm QMCPACK,spline3}$.}
\begin{adjustbox}{max width=1.0\textwidth}
\begin{tabular}{lrrrrrrrr}
\toprule
 & \multicolumn{3}{c}{QMCPACK} & \multicolumn{4}{c}{TurboRVB} & Difference \\ \cmidrule(lr){2-4}\cmidrule(lr){5-8}\cmidrule(lr){9-9}
 & $J^{\rm spline2}$ & $J^{\rm spline3}$ & Range & $J^{\rm exp3}$ & $J^{\rm pade3}$ & $J^{\rm exp4}$ & Range & $\Delta D_e$ \\
\midrule
H$_2$ & $109.48\pm0.00$ & $109.48\pm0.00$ & $0.00$ & $109.47\pm0.02$ & $109.50\pm0.02$ & $109.46\pm0.02$ & $0.03$ & $-0.01\pm0.03$ \\
CH & $83.46\pm0.02$ & $83.36\pm0.02$ & $0.10$ & $83.43\pm0.03$ & $83.45\pm0.03$ & $83.46\pm0.03$ & $0.04$ & $0.07\pm0.04$ \\
CF & $130.53\pm0.03$ & $131.09\pm0.02$ & $0.55$ & $130.99\pm0.04$ & $131.01\pm0.04$ & $130.96\pm0.04$ & $0.05$ & $-0.10\pm0.04$ \\
NH & $82.54\pm0.02$ & $82.30\pm0.01$ & $0.24$ & $82.66\pm0.03$ & $82.62\pm0.03$ & $82.72\pm0.03$ & $0.10$ & $0.37\pm0.03$ \\
OH & $106.61\pm0.03$ & $106.66\pm0.02$ & $0.05$ & $106.72\pm0.03$ & $106.69\pm0.03$ & $106.71\pm0.03$ & $0.03$ & $0.06\pm0.04$ \\
HF & $141.68\pm0.04$ & $141.78\pm0.02$ & $0.11$ & $141.78\pm0.03$ & $141.73\pm0.03$ & $141.76\pm0.03$ & $0.05$ & $0.00\pm0.03$ \\
N$_2$ & $222.59\pm0.05$ & $222.24\pm0.03$ & $0.35$ & $223.29\pm0.05$ & $223.01\pm0.05$ & $223.30\pm0.05$ & $0.29$ & $1.05\pm0.06$ \\
CO & $258.37\pm0.03$ & $258.59\pm0.03$ & $0.22$ & $258.86\pm0.04$ & $258.90\pm0.04$ & $258.80\pm0.04$ & $0.10$ & $0.28\pm0.05$ \\
CN & $177.03\pm0.06$ & $176.84\pm0.03$ & $0.19$ & $177.47\pm0.04$ & $177.37\pm0.04$ & $177.50\pm0.04$ & $0.13$ & $0.63\pm0.05$ \\
NO & $146.08\pm0.04$ & $145.99\pm0.02$ & $0.09$ & $146.67\pm0.04$ & $146.50\pm0.04$ & $146.62\pm0.04$ & $0.17$ & $0.68\pm0.05$ \\
O$_2$ & $116.18\pm0.06$ & $116.32\pm0.04$ & $0.13$ & $116.42\pm0.05$ & $116.35\pm0.04$ & $116.39\pm0.05$ & $0.07$ & $0.10\pm0.06$ \\
F$_2$ & $32.59\pm0.06$ & $32.82\pm0.04$ & $0.23$ & $32.74\pm0.05$ & $32.76\pm0.05$ & $32.72\pm0.05$ & $0.04$ & $-0.08\pm0.06$ \\
\bottomrule
\end{tabular}
\end{adjustbox}

\end{table*}

\clearpage
\subsection{Comparison to DTM}
\label{sec:si-jastrow-dtm}

\begin{figure}[H]
\centering
\includegraphics[width=0.5\textwidth]{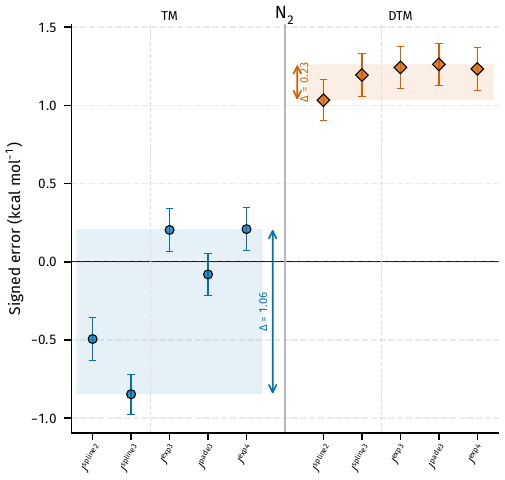}
\caption{Jastrow dependence of estimated TM and DTM localization errors for \ce{N2} with LDA/ccECP determinants.
The Jastrow labels correspond to those in Figure~\ref{fig:si-tm-jastrows}.
Shaded regions show the ranges across the five Jastrow/code variants: \printkcalmol[1.06] for TM and \printkcalmol[0.23] for DTM.
Error bars denote one propagated statistical standard error.
}
\label{fig:si-n2-jastrows}
\end{figure}

\clearpage
\section{Determinant and pseudopotential dependence}
\label{sec:si-nodal-dependence}

\subsection{Error metrics}
\label{sec:si-nodal-error-metrics}

\begin{table}[htbp]
\centering
\footnotesize
\caption{\label{tab:figure3_error_metrics}Estimated localization-error metrics underlying Figure 3 of the main text for the 12 diatomics, in \printkcalmol{}. Errors are measured against the matching AE-DMC+$\Delta_{\rm PP}$ reference and remain subject to the systematic contributions discussed in the main text. MAE, RMSE, and MSE denote the mean absolute, root-mean-square, and mean signed errors, respectively. LA uses $\tau=0.03$ Ha$^{-1}$ and TM, DLA, and DTM use $0.003$ Ha$^{-1}$.}
\begin{adjustbox}{max width=1.0\textwidth}
\begin{tabular}{llrrr}
\toprule
Determinant/PP & Scheme & MAE & RMSE & MSE \\ 
\midrule
$\omega$B97M-V/ccECP & LA & $0.46$ & $0.57$ & $0.41$ \\
 & TM & $0.26$ & $0.31$ & $-0.07$ \\
 & DLA & $1.11$ & $1.46$ & $1.11$ \\
 & DTM & $0.73$ & $0.96$ & $0.73$ \\
LDA/ccECP & LA & $0.31$ & $0.39$ & $0.23$ \\
 & TM & $0.32$ & $0.41$ & $-0.18$ \\
 & DLA & $1.05$ & $1.37$ & $1.05$ \\
 & DTM & $0.55$ & $0.69$ & $0.55$ \\
LDA/BFD & LA & $0.28$ & $0.35$ & $0.06$ \\
 & TM & $0.41$ & $0.52$ & $-0.28$ \\
 & DLA & $1.37$ & $1.73$ & $1.37$ \\
 & DTM & $0.70$ & $0.86$ & $0.70$ \\
LDA/eCEPP & LA & $0.31$ & $0.45$ & $0.14$ \\
 & TM & $0.45$ & $0.57$ & $-0.35$ \\
 & DLA & $1.00$ & $1.30$ & $0.99$ \\
 & DTM & $0.43$ & $0.56$ & $0.39$ \\
\bottomrule
\end{tabular}
\end{adjustbox}

\end{table}

\clearpage
\subsection{Atomization energy estimates}
\label{sec:si-nodal-atomization}

Table~\ref{tab:atomization_localization_ldaccecp} gives the LDA/ccECP baseline for these comparisons.

\begin{table*}[htbp]
\centering
\footnotesize
\setlength{\tabcolsep}{3pt}
\caption{\label{tab:atomization_localization_wb97mv_ccecp}QMCPACK $\omega$B97M-V/ccECP atomization energies for the 12 diatomics using LA, TM, DLA, and DTM, together with the corrected all-electron reference, in \printkcalmol{}. LA uses $\tau=0.03$ Ha$^{-1}$ and the other schemes use $0.003$ Ha$^{-1}$. The reference uses the matching determinant at $\tau=0.0003$ Ha$^{-1}$. Uncertainties are one propagated statistical standard error, treating $\Delta_{\rm PP}$ as fixed; systematic uncertainty in the correction is not included.}
\begin{adjustbox}{max width=1.0\textwidth}
\begin{tabular}{lrrrrr}
\toprule
 & \shortstack{LA\\$\tau=0.03$} & \shortstack{TM\\$\tau=0.003$} & \shortstack{DLA\\$\tau=0.003$} & \shortstack{DTM\\$\tau=0.003$} & AE-DMC+$\Delta_{\rm PP}$ \\ 
\midrule
H$_2$ & $109.46\pm0.01$ & $109.49\pm0.01$ & $109.49\pm0.00$ & $109.49\pm0.01$ & $109.47\pm0.01$ \\
CH & $83.73\pm0.02$ & $83.36\pm0.02$ & $83.98\pm0.02$ & $84.15\pm0.02$ & $83.73\pm0.05$ \\
CF & $131.68\pm0.03$ & $131.14\pm0.03$ & $132.19\pm0.03$ & $132.12\pm0.02$ & $131.35\pm0.08$ \\
NH & $82.50\pm0.01$ & $82.31\pm0.02$ & $83.34\pm0.02$ & $83.40\pm0.01$ & $82.80\pm0.02$ \\
OH & $106.64\pm0.02$ & $106.50\pm0.02$ & $107.15\pm0.02$ & $106.70\pm0.01$ & $106.51\pm0.06$ \\
HF & $141.75\pm0.02$ & $141.56\pm0.02$ & $142.20\pm0.03$ & $141.63\pm0.01$ & $141.43\pm0.05$ \\
N$_2$ & $223.19\pm0.02$ & $222.28\pm0.03$ & $225.34\pm0.04$ & $224.39\pm0.03$ & $222.83\pm0.15$ \\
CO & $259.30\pm0.03$ & $258.56\pm0.03$ & $260.55\pm0.03$ & $259.59\pm0.03$ & $258.30\pm0.13$ \\
CN & $177.94\pm0.04$ & $177.09\pm0.04$ & $180.21\pm0.03$ & $179.33\pm0.02$ & $177.24\pm0.17$ \\
NO & $146.65\pm0.03$ & $145.83\pm0.03$ & $147.59\pm0.03$ & $147.11\pm0.03$ & $146.03\pm0.12$ \\
O$_2$ & $116.53\pm0.04$ & $115.95\pm0.03$ & $116.48\pm0.04$ & $116.06\pm0.03$ & $115.57\pm0.13$ \\
F$_2$ & $32.36\pm0.04$ & $31.85\pm0.04$ & $31.55\pm0.03$ & $31.60\pm0.04$ & $31.53\pm0.12$ \\
\bottomrule
\end{tabular}
\end{adjustbox}

\end{table*}

\clearpage
\begin{table*}[htbp]
\centering
\footnotesize
\setlength{\tabcolsep}{3pt}
\caption{\label{tab:atomization_localization_lda_bfd}QMCPACK LDA/BFD atomization energies for the 12 diatomics using LA, TM, DLA, and DTM, together with the corrected all-electron reference, in \printkcalmol{}. LA uses $\tau=0.03$ Ha$^{-1}$ and the other schemes use $0.003$ Ha$^{-1}$. The reference uses the matching determinant at $\tau=0.0003$ Ha$^{-1}$. Uncertainties are one propagated statistical standard error, treating $\Delta_{\rm PP}$ as fixed; systematic uncertainty in the correction is not included.}
\begin{adjustbox}{max width=1.0\textwidth}
\begin{tabular}{lrrrrr}
\toprule
 & \shortstack{LA\\$\tau=0.03$} & \shortstack{TM\\$\tau=0.003$} & \shortstack{DLA\\$\tau=0.003$} & \shortstack{DTM\\$\tau=0.003$} & AE-DMC+$\Delta_{\rm PP}$ \\ 
\midrule
H$_2$ & $109.91\pm0.01$ & $109.93\pm0.01$ & $109.93\pm0.01$ & $109.93\pm0.00$ & $109.93\pm0.01$ \\
CH & $82.81\pm0.02$ & $82.67\pm0.02$ & $83.68\pm0.02$ & $83.68\pm0.02$ & $83.06\pm0.04$ \\
CF & $131.13\pm0.03$ & $130.85\pm0.03$ & $132.55\pm0.03$ & $132.07\pm0.03$ & $131.21\pm0.08$ \\
NH & $80.73\pm0.02$ & $80.58\pm0.01$ & $81.85\pm0.02$ & $81.85\pm0.01$ & $81.21\pm0.04$ \\
OH & $104.31\pm0.02$ & $104.21\pm0.02$ & $105.00\pm0.02$ & $104.55\pm0.02$ & $104.22\pm0.05$ \\
HF & $137.43\pm0.02$ & $137.30\pm0.01$ & $138.08\pm0.02$ & $137.43\pm0.02$ & $137.13\pm0.04$ \\
N$_2$ & $220.94\pm0.04$ & $220.17\pm0.03$ & $224.02\pm0.03$ & $222.52\pm0.03$ & $221.27\pm0.13$ \\
CO & $257.98\pm0.04$ & $257.42\pm0.03$ & $260.57\pm0.03$ & $258.96\pm0.03$ & $257.66\pm0.12$ \\
CN & $176.00\pm0.03$ & $175.38\pm0.03$ & $179.56\pm0.03$ & $177.95\pm0.03$ & $176.19\pm0.11$ \\
NO & $145.61\pm0.04$ & $144.94\pm0.02$ & $147.32\pm0.03$ & $146.37\pm0.02$ & $145.56\pm0.09$ \\
O$_2$ & $117.08\pm0.04$ & $116.72\pm0.04$ & $117.65\pm0.05$ & $116.90\pm0.04$ & $116.60\pm0.11$ \\
F$_2$ & $33.21\pm0.04$ & $32.94\pm0.02$ & $32.67\pm0.04$ & $32.63\pm0.03$ & $32.41\pm0.10$ \\
\bottomrule
\end{tabular}
\end{adjustbox}

\end{table*}

\clearpage
\begin{table*}[htbp]
\centering
\footnotesize
\setlength{\tabcolsep}{3pt}
\caption{\label{tab:atomization_localization_lda_ecepp}QMCPACK LDA/eCEPP atomization energies for the 12 diatomics using LA, TM, DLA, and DTM, together with the corrected all-electron reference, in \printkcalmol{}. LA uses $\tau=0.03$ Ha$^{-1}$ and the other schemes use $0.003$ Ha$^{-1}$. The reference uses the matching determinant at $\tau=0.0003$ Ha$^{-1}$. Uncertainties are one propagated statistical standard error, treating $\Delta_{\rm PP}$ as fixed; systematic uncertainty in the correction is not included.}
\begin{adjustbox}{max width=1.0\textwidth}
\begin{tabular}{lrrrrr}
\toprule
 & \shortstack{LA\\$\tau=0.03$} & \shortstack{TM\\$\tau=0.003$} & \shortstack{DLA\\$\tau=0.003$} & \shortstack{DTM\\$\tau=0.003$} & AE-DMC+$\Delta_{\rm PP}$ \\ 
\midrule
H$_2$ & $109.43\pm0.01$ & $109.45\pm0.00$ & $109.45\pm0.01$ & $109.26\pm0.01$ & $109.47\pm0.01$ \\
CH & $83.07\pm0.02$ & $82.92\pm0.02$ & $83.70\pm0.02$ & $83.70\pm0.01$ & $83.31\pm0.04$ \\
CF & $130.35\pm0.03$ & $129.80\pm0.02$ & $131.17\pm0.03$ & $130.88\pm0.03$ & $130.36\pm0.08$ \\
NH & $81.93\pm0.02$ & $81.76\pm0.01$ & $82.79\pm0.02$ & $82.76\pm0.01$ & $82.30\pm0.04$ \\
OH & $106.96\pm0.02$ & $106.80\pm0.03$ & $107.40\pm0.02$ & $106.87\pm0.03$ & $106.79\pm0.05$ \\
HF & $141.72\pm0.02$ & $141.55\pm0.02$ & $142.22\pm0.02$ & $141.47\pm0.02$ & $141.47\pm0.04$ \\
N$_2$ & $220.64\pm0.03$ & $219.71\pm0.03$ & $223.07\pm0.04$ & $221.77\pm0.04$ & $220.67\pm0.13$ \\
CO & $257.66\pm0.04$ & $256.99\pm0.02$ & $259.50\pm0.03$ & $258.14\pm0.03$ & $257.61\pm0.12$ \\
CN & $175.49\pm0.03$ & $174.67\pm0.04$ & $178.49\pm0.04$ & $176.97\pm0.02$ & $175.85\pm0.11$ \\
NO & $145.98\pm0.03$ & $145.09\pm0.03$ & $146.90\pm0.03$ & $146.20\pm0.02$ & $145.65\pm0.09$ \\
O$_2$ & $117.32\pm0.05$ & $116.67\pm0.03$ & $117.14\pm0.04$ & $116.63\pm0.05$ & $116.55\pm0.11$ \\
F$_2$ & $32.79\pm0.03$ & $32.06\pm0.03$ & $31.78\pm0.05$ & $31.77\pm0.04$ & $31.65\pm0.10$ \\
\bottomrule
\end{tabular}
\end{adjustbox}

\end{table*}
